\documentclass[10pt,twocolumn,letterpaper]{article}
\usepackage[letterpaper,margin=1in,columnsep=0.28in]{geometry}
\usepackage[T1]{fontenc}
\usepackage[utf8]{inputenc}
\usepackage{times,microtype}
\usepackage{amsmath,amssymb,amsthm}
\usepackage[numbers,square,sort&compress]{natbib}

\usepackage{graphicx,booktabs,array,tabularx,multirow}
\usepackage[table]{xcolor}
\usepackage[small,labelfont=bf]{caption}
\usepackage{float}
\newfloat{algorithm}{tbp}{loa}
\floatname{algorithm}{Algorithm}
\usepackage{algpseudocode}
\usepackage{enumitem,titlesec,placeins}
\usepackage{xurl}
\usepackage[hidelinks]{hyperref}
\definecolor{CPEBlue}{HTML}{17689A}
\definecolor{CPEOrange}{HTML}{C56A26}
\setlist[itemize]{leftmargin=*,itemsep=2pt,topsep=4pt}
\setlist[enumerate]{leftmargin=*,itemsep=2pt,topsep=4pt}
\titleformat{\section}{\large\bfseries}{\thesection}{0.6em}{}
\titleformat{\subsection}{\normalsize\bfseries}{\thesubsection}{0.5em}{}
\titlespacing*{\section}{0pt}{10pt plus 2pt minus 1pt}{5pt plus 1pt}
\titlespacing*{\subsection}{0pt}{7pt plus 1pt}{3pt plus 1pt}

\theoremstyle{definition}

\theoremstyle{remark}

\makeatletter
\def\@maketitle{\newpage\null\vskip 0.25em%
\begin{center}%
{\Large\bfseries\@title\par}%
\vskip 0.8em%
{\large\@author\par}%
\vskip 0.35em%
{\normalsize College of Computing and Data Science\\
Nanyang Technological University, Singapore\par}%
\vskip 0.25em%
{\small\href{mailto:pw.xing@ntu.edu.sg}{\texttt{pw.xing@ntu.edu.sg}}\par}%
\end{center}\vskip 0.8em}
\makeatother
\hypersetup{pdftitle={CPE: Certified Partial Execution for Consensus-Based Program Selection},pdfauthor={Pengwei Xing},pdfsubject={Reference-preserving program selection through partial execution},pdfkeywords={CPE, code generation, consensus-based selection, partial execution, verification}}
\title{CPE: Certified Partial Execution for Consensus-Based Program Selection}
\author{Pengwei Xing}
\date{}
\begin{document}
\maketitle
\begin{abstract}
Selecting a program from language-model samples can require thousands of program--test executions after generation has finished. We introduce \emph{Certified Partial Execution} (CPE), a partition-based evaluator that can determine the same candidate and complete test record as exhaustive evaluation before all execution outcomes are known. CPE accepts a prescribed consensus score that is nondecreasing in passing-test weight and candidate support. Building on partial-feedback certification, it groups unfinished candidates by their observed outcomes, queries tests within a selected block, and bounds the scores of both revealed and unrevealed result groups. It stops when unknown outcomes cannot change the selected candidate or its complete record, under fixed execution outcomes, monotone numerical scoring, and a fixed candidate-index tie rule. Across 77 historical development matrices, the same CPE algorithm reduces aggregate queries by 21.79\% to 34.25\% under four scoring rules, preserving each rule's exhaustive candidate and complete record in every run. In a 12-task comparison on HumanEval and MBPP with archived CodeGen/StarCoder candidates and the square-root consensus score, CPE reduces physical test executions by 26.0\% and aggregate verification wall time by 23.6\% relative to exhaustive evaluation. All 24 runs of CPE match their checked reference outputs. Measurements include selection and execution overheads under a common four-worker backend.
\end{abstract}

\section{Introduction}
\label{sec:introduction}
A coding assistant is asked to write a function that checks whether all tuples in a list have equal length. It generates several plausible programs, but must return one. Running these programs on test inputs provides evidence for that choice, a strategy used in execution-based filtering and consensus-based selection~\citep{humaneval2021,alphacode2022,codet2023}. Each supplied test specifies a pass/fail check, and the candidate pool and tests remain fixed during selection. The cost grows with both the candidate pool and the test set: one recorded instance of this request contains 32 programs and 48 generated tests, requiring 1,536 program--test executions if every pair is evaluated. Must the assistant acquire all of these results to make the same selection?

Consider the smaller example in Table~\ref{tab:intro-example}, with three programs, $A$, $B$, and $C$, and four tests. To interpret the table, we first need to know how the selector uses test results. Programs with identical complete pass/fail records form a group. For this introductory example, fix a square-root consensus score that rewards both passing tests and agreement among programs. With unit weights, it is
\[
\text{group score}=\text{passed tests}\times\sqrt{\text{group size}},
\]
where ``passed tests'' counts passes in the group's shared complete record and ``group size'' counts candidate programs with that record. The rule takes the square root of the group size and multiplies it by the passed-test count, as in the released CodeT implementation~\citep{codet2023,codet_impl}. The selector returns the earliest program in the highest-scoring group; the same candidate order resolves ties between groups. Here that order is $A$, then $B$, then $C$. This concrete score lets us calculate when to stop; Section~\ref{sec:cpe-contract} defines the broader scoring family supported by CPE.

\begin{table}[H]
\centering
\small
\setlength{\tabcolsep}{9pt}
\begin{tabular}{lcccc}
\toprule
Program & $T_1$ & $T_2$ & $T_3$ & $T_4$ \\
\midrule
$A$ & Pass & Pass & Pass & Fail \\
$B$ & ? & ? & ? & Fail \\
$C$ & ? & ? & ? & Fail \\
\bottomrule
\end{tabular}
\caption{\textbf{Can the six unknown results change the selected program?} A constructed example after six of twelve executions. Pass and Fail are observed outcomes; each question mark is an unexecuted program--test pair.}
\label{tab:intro-example}
\end{table}

Program $A$ already guarantees its group a score of $3\sqrt{1}=3$. Could the six unknown results make the selector return $B$ or $C$ instead? A program that passes all three remaining tests has exactly the same complete record as $A$. It therefore joins $A$'s group and increases that group's score, while $A$ remains its earliest member. A program that forms a different group must fail at least one of those three tests, in addition to the observed failure on $T_4$. Such a competing group can pass at most two tests and contain at most the two programs $B$ and $C$. Even its best possible score is therefore $2\sqrt{2}<3$. Every way of filling the six question marks returns $A$, with the already known record (Pass, Pass, Pass, Fail). The unknown results can change the final group size and score, but cannot change the required output.

This state can be reached without knowing any unexecuted result. First, complete $A$'s four tests. With only $A$ completed, our partition schedule gives priority to tests that $A$ failed. It therefore applies $T_4$, the only such test, to $B$ and $C$. If both programs fail, the table is obtained and the argument above permits stopping after six executions. Other outcomes can require further tests. The example illustrates a sufficient reason to stop, rather than a fixed fraction of executions that can always be saved.

The general opportunity is to determine a selection without learning every fact used by exhaustive evaluation. The example succeeds because unfinished programs have only two possible roles: they can strengthen the selected group, or form a competing group whose best score is already too low. Larger candidate pools make this reasoning harder. Several different complete records may remain possible within an unfinished set of programs, and each record's final support is still unknown. An execution algorithm must track these possibilities, decide which test results to acquire next, and recognize when none of the remaining possibilities can change the returned program.

We introduce \emph{Certified Partial Execution} (CPE), a partition-based evaluator that performs this reasoning for a prescribed program-selection rule. CPE stores completed test records and organizes unfinished programs into blocks whose members have been queried on the same tests and agree on their observed outcomes. Programs in one block may ultimately belong to different complete-record groups. Executing one additional test for each program in a block can split that block and reduce the number of programs that could support the same competing record. CPE uses the observed results to maintain a guaranteed score for the current leader and upper score bounds for competing groups, including records that have not yet been fully observed. It acquires more results until every competitor is ruled out and the earliest member of the winning group is determined. These checks provide a \emph{stopping certificate}: all complete execution matrices consistent with the observations give the same selected candidate and its complete test record. Retaining that full record allows the chosen program's result on every supplied test to remain available for inspection, even though other programs' records are incomplete.

CPE develops the partial-feedback certification principle used for mode identification~\citep{arnal2024mode} into an execution algorithm for scored program groups. Here a candidate's complete test record plays the role of a label, but a test reveals only one entry of that label, and a group's score depends on test performance as well as support. Our analysis covers scores that are nondecreasing in both quantities. With the candidate pool, tests, execution outcomes, scoring arithmetic, and tie rule fixed, CPE preserves the exhaustive selector's output. This is an agreement guarantee about the selection procedure; whether the returned program solves the user's request still depends on the tests and selection rule. The goal is to avoid acquiring evidence that can no longer affect the decision, alongside ordinary execution optimizations such as batching and parallel workers.

\begin{figure*}[t]
\centering
\includegraphics[width=\textwidth]{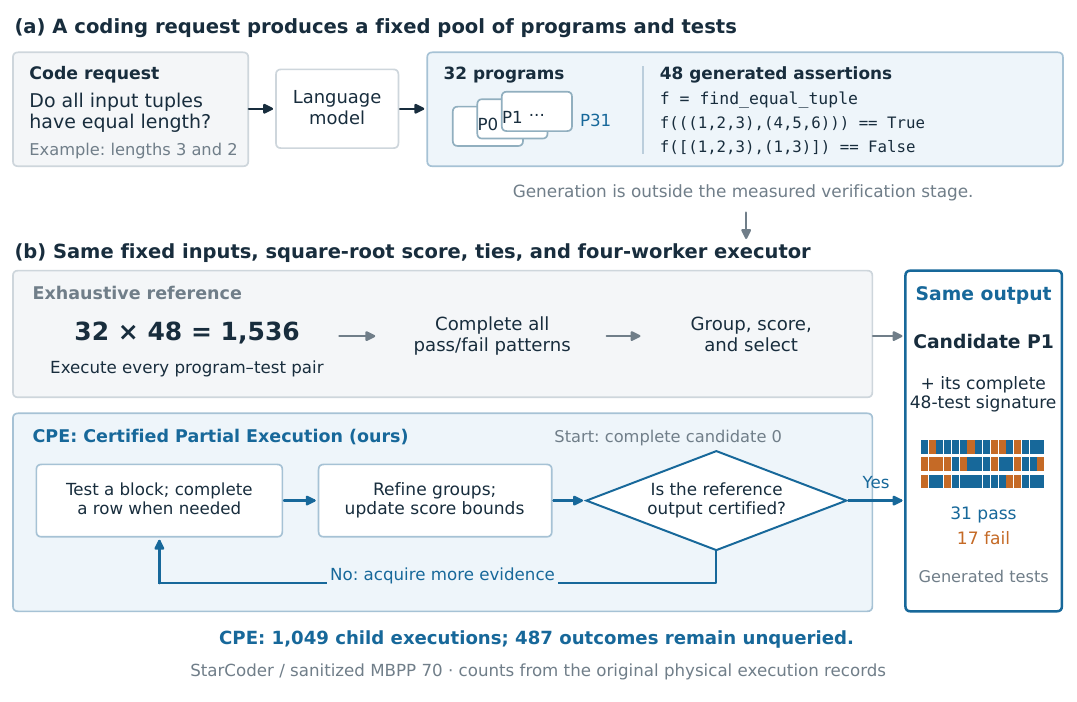}
\caption{\textbf{CPE reduces execution in the program-selection stage.}
The recorded StarCoder / sanitized MBPP 70 workload contains 32 programs and 48 generated tests. Exhaustive execution resolves all 1,536 pairs. CPE first completes candidate 0, then tests unfinished blocks and completes single-candidate blocks as needed. It updates score bounds and stops when the exhaustive reference's candidate and complete pass/fail record are fixed. Both methods return candidate 1 with 31 passes and 17 failures; \textsc{CPE} uses 1,049 child executions and leaves 487 outcomes unqueried. Generation precedes the measured verification stage. Figure~\ref{fig:trace} shows the corresponding certificate.}
\label{fig:overview}
\end{figure*}

Figure~\ref{fig:overview} returns to the 32-program, 48-test request. CPE determines the same candidate and complete test record after 1,049 of the 1,536 executions, leaving 487 outcomes unknown. Across the fixed 12-task comparison, it reduces physical executions by 26.0\% and aggregate verification wall time by 23.6\% relative to exhaustive evaluation. These measurements include selector and execution-management costs under a shared four-worker backend. The experiments separately examine output preservation at comparable query cost, reuse of the same algorithm across four scoring rules, and measured verification time. Internal execution variants and their full results are reported in Appendix~\ref{app:configuration-controls}.

The paper makes three contributions. First, it gives a concrete partial-execution algorithm that bounds both support for already observed records and the scores of records that remain unseen. Second, it proves when these bounds are sufficient to preserve the returned candidate and its complete record, including candidate-order ties. Third, it evaluates the resulting execution savings and verification time under a published consensus score, with task-level results, a comparison with confidence-based stopping, and reuse across four supported monotone scoring rules. In a replay on 77 historical matrices, CPE returns the same program and record as exhaustive selection for each of four scoring rules.

\section{Related Work}
\label{sec:related_work}

\paragraph{From program generation to execution-based selection.}
Code language models can produce multiple solutions to a natural-language specification, and repeated sampling increases the chance that a pool contains a useful solution \citep{humaneval2021,mbpp2021}. Turning that pool into a small set of outputs requires an additional selection procedure. AlphaCode filters and clusters samples using program behavior \citep{alphacode2022}. CodeT makes the tests themselves part of generation: candidates with identical sets of passed tests form a signature group (its consensus group), whose score combines test passes and candidate support \citep{codet2023}. Its released agreement implementation uses the passed-test count times the square root of the candidate count \citep{codet_impl}. CPE addresses the execution needed to recover a fixed consensus-based selection. We use this published score as the main instance of the monotone group-scoring rules supported by CPE.

\paragraph{Interpreting and acquiring execution evidence.}
B4 models selection through a Bayesian posterior over a passing matrix \citep{b4_2024}, while ACES weights tests through leave-one-out ranking consistency \citep{aces2026}. These methods improve how an observed execution matrix is interpreted; ACES's reported reranking cost excludes the code executions themselves. Other approaches adapt the evidence being acquired. Oracle-Guided Program Selection uses differential testing to create distinguishing inputs and asks an LLM to choose among the observed outputs \citep{llmcodechoice2024}. S* similarly synthesizes inputs for pairwise comparisons during test-time code selection \citep{sstar2025}. CPE starts after candidates, tests, score, and tie rule have been fixed. It queries selected entries of the fixed execution matrix and checks whether any remaining unknown outcomes could still change the reference output.

\paragraph{Stopping early in code generation.}
Adaptive-Consistency uses confidence in the most frequent responses to decide whether to sample another program~\citep{aggarwal2023ac}. When a candidate pool already exists, its stopping rule also suggests a way to limit how many of those programs to execute. Section~\ref{sec:selection} compares a binary adaptation with CPE. Confidence in individual test outcomes and a guarantee about the highest-scoring complete record address different questions. Section~\ref{sec:generality} additionally evaluates binary execution agreement~\citep{shi2022mbr,b4repo2024} and the hard product score discussed by Menet et al.~\citep{menet2026testing} within the supported monotone family.

\paragraph{Partial feedback and exact identification.}
Arnal, Cabannes, and Perchet develop admissible partitions and a finite-batch algorithm for identifying an empirical mode without fully identifying every sample \citep[full version, Definition~6 and Algorithm~6]{arnal2024mode}. Their work establishes the partial-information certification principle used by CPE. Code selection introduces a different observation interface and score: one query reveals one coordinate of an implicit execution signature, and a group's score combines weighted test passes with candidate multiplicity. CPE supplies score bounds for both revealed and unrevealed signatures, handles candidate-index ties, and connects these decisions to an execution scheduler. The empirical question is how much execution can be omitted after paying for those operations.

\paragraph{Classical test prioritization.}
Regression testing orders tests to acquire useful evidence earlier. Total and additional coverage prioritize the amount of already modeled behavior a test can exercise~\citep{rothermel2001}; adaptive random prioritization trades this greedy objective for diverse coverage~\citep{jiang2009}; cost-cognizant prioritization discounts information by execution cost~\citep{malishevsky2006}. Generalized binary search instead favors balanced splits of the remaining hypotheses~\citep{nowak2011}. These criteria choose the next observation, whereas our certificate decides whether enough observations have been acquired. Appendix~\ref{sec:inherited-priorities} summarizes checks of their local adaptations under the same certificate, using only completed candidate signatures and costs of previously queried cells as priority features.

\paragraph{Models, benchmarks, and artifacts.}
HumanEval and MBPP provide the function-level tasks \citep{humaneval2021,mbpp2021}. The main execution study uses archived CodeGen and StarCoder generations distributed with B4's public replication artifacts \citep{codegen2023,starcoder2023,b4data2024,b4repo2024}. Development additionally uses newly generated Qwen2.5-Coder-3B-Instruct outputs \citep{qwen25coder2024,qwen25coder_model}. Section~\ref{sec:experiments} and the appendix specify these workload sources, their distinct MBPP versions, and how source-task identities are separated between development and the main comparison.


\newtheorem{cpelemma}{Lemma}[section]
\newtheorem{cpetheorem}[cpelemma]{Theorem}
\newtheorem{cpeproposition}[cpelemma]{Proposition}

\section{Preliminaries and Problem Definition}
\label{sec:cpe-method}

We study consensus-based program selection, where groups of candidates
with identical test outcomes receive a common score. The exhaustive
reference runs every candidate on every generated test, then applies a
fixed scoring and tie-breaking rule. Certified Partial Execution (CPE)
receives the same candidates, tests, and scorer, and seeks to omit
executions whose results can no longer change that decision. It must
return the candidate index and complete pass/fail record selected by the
exhaustive reference.

\subsection{The reference decision}
\label{sec:cpe-contract}

Represent execution outcomes as a table whose rows are candidate programs
and whose columns are generated tests. Let \(I=\{0,\ldots,n-1\}\) and
\(J=\{1,\ldots,m\}\) index them, with \(n\geq1\).
The entry \(E_{ij}\) of a fixed matrix \(E\in\{0,1\}^{n\times m}\) is one
when candidate \(i\) passes test \(j\) under the declared execution rules,
and zero otherwise. The evaluator obtains an entry by querying that
program--test pair; unqueried entries remain unavailable.
Every response must agree with the same fixed matrix. This is the
coordinate-query interface used in the analysis.
Section~\ref{sec:experiments} specifies the measured execution rules,
including the treatment of timeouts and exceptions.

Candidate \(i\)'s complete pass/fail record
\(v_i=(E_{i1},\ldots,E_{im})\) is its \emph{execution signature}.
Candidates with identical complete records form a signature group.
Each candidate has a positive integer multiplicity \(w_i\), and each test
has a positive integer weight \(t_j\). The group score combines the total
weight of its passing tests with the total multiplicity of the candidates
sharing that signature:
\begin{equation}
 \begin{aligned}
 P(v)&=\sum_{j\in J}t_jv_j,\qquad C_E(v)=\sum_{i:v_i=v}w_i,\\
 s_E(v)&=\phi\bigl(P(v),C_E(v)\bigr).
 \end{aligned}
 \label{eq:cpe-reference-score}
\end{equation}
Here \(P(v)\) is the total passing-test weight: \(t_jv_j\)
contributes \(t_j\) when \(v_j=1\) and zero when \(v_j=0\).
The sum for \(C_E(v)\) includes only candidates whose complete signature
\(v_i\) equals \(v\), adding each such candidate's multiplicity \(w_i\).
The prescribed scorer \(\phi\) maps these two quantities to the group
score \(s_E(v)\). The subscript \(E\) indicates that group membership,
and hence support and score, is determined by the complete outcome matrix.
With unit weights, \(P(v)\) and \(C_E(v)\) reduce to the number of passed
tests and the number of group members, respectively.

Write \(T=\sum_jt_j\) and \(W=\sum_iw_i\).
We require \(\phi:\{0,\ldots,T\}\times\{1,\ldots,W\}
\rightarrow\mathbb R_{\geq0}\) to be deterministic, finite, and
nondecreasing in each argument. This condition is sufficient for the bounds
below; it does not require differentiability or strict monotonicity.
The family includes the square-root consensus score \(\phi(P,C)=P\sqrt C\),
MaxPass \(\phi(P,C)=P\), binary signature support (binary MBR-Exec)
\(\phi(P,C)=C\), and
the hard product \(\phi(P,C)=PC\). The second and third rules ignore one
argument while remaining nondecreasing in both. The choice of \(\phi\)
defines the reference selector; CPE must preserve the exhaustive
decision for whichever supported scorer is chosen.
Section~\ref{sec:generality} evaluates all four instances with the same
CPE algorithm and certificate. Changing the scorer can change the reference
winner and the queries needed to certify it; it does not introduce another
execution algorithm.

The reference selects the highest-scoring group. If scores tie, it selects
the group whose earliest candidate occurs first in the supplied list,
and returns that candidate. Writing \(a_E(v)=\min\{i:v_i=v\}\), its unique
decision is
\begin{equation}
 \begin{aligned}
 v^\star&=
 \mathop{\arg\min}_{v:C_E(v)>0}
       \bigl(-s_E(v),a_E(v)\bigr),\\
 \operatorname{Ref}(E)&=\bigl(a_E(v^\star),v^\star\bigr).
 \end{aligned}
 \label{eq:cpe-reference-choice}
\end{equation}
The restriction \(C_E(v)>0\) considers only signatures actually present
in \(E\). For each such group, the pair \((-s_E(v),a_E(v))\) places
its negated score first and its earliest member index second. The
\(\arg\min\) compares first components, so a larger score gives a smaller
value and is preferred; only equal scores require comparing the second
components, with the smaller index preferred. The minimizing signature
is \(v^\star\), and \(\operatorname{Ref}(E)\) returns its earliest candidate
\(a_E(v^\star)\) together with the complete signature \(v^\star\).
Our output contract preserves both quantities. Once they are fixed, the
remaining members and exact final score of the winning group may still
be unknown.

\paragraph{Scoring arithmetic is part of the contract.}
The exhaustive reference and the bound calculations use the same numerical
scorer. The theorem concerns the values actually returned by that
function, which must be deterministic, finite, and nondecreasing in each
argument at every input used by the reference or the bounds, including
inputs that arise only in upper-bound calculations.

\paragraph{CodeT-score instantiation.}
The runtime evaluation instantiates CPE with the CodeT scorer, which
multiplies the passing-test weight by the square root of the candidate
support. The ideal real-valued CodeT-score function \(p\sqrt c\) satisfies
the conditions above. Its numerical implementations use either
\(\texttt{float}(p)\,\texttt{sqrt}(\texttt{float}(c))\) or the B4-compatible
path \(\texttt{float}(p)\,(\texttt{int}(c)\texttt{**}0.5)\); the reference
and bounds use the same selected path.
Although \(p\sqrt c\) and \(p^2c\) induce the same ordering in exact real
arithmetic, substituting the latter can change floating-point ties and
therefore the selected candidate. Appendix~\ref{app:cpe-arithmetic}
gives an explicit example.

When \(m=0\), all candidates have the empty signature and the reference
returns \((0,())\) without queries.

\section{Method: Certified Partial Execution}
\label{sec:cpe-algorithm}
CPE combines score bounds, a stopping certificate, and an execution
schedule. It stores the outcomes obtained so far, called the partial
transcript, and computes a guaranteed score and an upper score for groups
that could affect the result. The stopping
condition checks that competing groups have been excluded by their bounds
and that the earliest member of the leading group is determined.
Together these checks provide a \emph{stopping certificate}: the remaining
outcomes cannot change the required reference output. This guarantee
concerns agreement with the selection rule; it does not assess whether
the selected program solves the underlying programming task.
If the checks do not yet succeed, the evaluator queries more entries.
The construction specializes the admissible-partition idea
\citep{arnal2024mode} to the monotone signature-group scores and
execution-query interface above.

In this paper, CPE denotes the partition algorithm in
Algorithm~\ref{alg:cpe-partition}, using the sharper bound for unrevealed
signatures. The supplied scorer defines \emph{which decision to preserve};
CPE determines \emph{which execution outcomes to acquire}. Alternative
execution configurations are examined as internal controls in
Appendix~\ref{app:configuration-controls}.

\subsection{What a partial transcript tells us}
\label{sec:cpe-state}

At the end of an algorithmic action, completed candidates are grouped by
their full signatures. Let \(\mathcal K\) contain the signatures revealed
by at least one completed row, and let \(D_v\) contain the completed rows
with signature \(v\in\mathcal K\).
Candidates whose tests are unfinished are kept in \emph{blocks}, each
corresponding to a leaf of the partition tree. A block \(b\in\mathcal B\)
contains rows \(R_b\) queried on exactly the same test set \(J_b\), with
the same observed values \(f_b:J_b\rightarrow\{0,1\}\).
No row in the block has an additional observation outside \(J_b\).
The block's possible complete signatures form
\begin{equation}
 \Omega_b=\{v\in\{0,1\}^m:
                    v_j=f_b(j)\ \text{for all }j\in J_b\}.
 \label{eq:cpe-domain}
\end{equation}
The domain \(\Omega_b\) contains all length-\(m\) binary signatures
consistent with block \(b\)'s observations. On each queried test
\(j\in J_b\), the entry \(v_j\) must retain the recorded value
\(f_b(j)\); every unqueried coordinate may still be zero or one.
For example, if the only observations are a pass on the first test and
a failure on the second, every compatible signature begins with \(10\).
The row sets \(D_v\) and \(R_b\) are disjoint and cover \(I\).
Different unfinished blocks have disjoint compatible domains because they
were separated by an observed outcome. A revealed signature may still
agree with an unfinished block: some rows in that block could later join
its signature group. Revealing a signature therefore does not determine
all of its group members.

For a revealed signature \(v\), its passing-test weight \(P(v)\) is
already known. The remaining uncertainty is its total candidate support.
For any set of rows \(A\), write \(w(A)=\sum_{i\in A}w_i\), and let
\(R(v)=\bigcup_{b:v\in\Omega_b}R_b\) contain the unfinished rows still
compatible with \(v\). Counting only confirmed members gives a lower
score; counting every possible additional member gives an upper score:
\begin{equation}
\begin{aligned}
 L_v&=\phi\bigl(P(v),w(D_v)\bigr),
 \\
 U_v&=\phi\bigl(P(v),w(D_v)+w(R(v))\bigr).
\end{aligned}
\label{eq:cpe-known-bounds}
\end{equation}
Both bounds keep the same passing-test weight \(P(v)\), since the
complete signature \(v\) is already known. They differ only in candidate
support: \(L_v\) counts the confirmed members \(D_v\), whereas \(U_v\)
additionally counts every unfinished compatible row in \(R(v)\) as a
potential member. The actual support \(C_E(v)\) lies between \(w(D_v)\)
and \(w(D_v)+w(R(v))\). Because \(\phi\) is nondecreasing in support,
substituting these endpoints gives a guaranteed lower score and a safe
upper score. To apply the reference tie rule, we also record its earliest
confirmed and earliest possible member:
\begin{equation}
 c_v=\min D_v,\qquad
 a_v=\min\bigl(D_v\cup R(v)\bigr).
\label{eq:cpe-known-indices}
\end{equation}
Here \(c_v\) is the smallest index among confirmed members \(D_v\),
while \(a_v\) also admits the unfinished compatible rows \(R(v)\).
Thus \(a_v\leq c_v\); a strict inequality means that an earlier unfinished
candidate could still join the group. Every matrix compatible with the
transcript satisfies \(L_v\leq s_E(v)\leq U_v\) and
\(a_E(v)\geq a_v\). These bounds cover both routes to winning: a higher
score and an earlier candidate at the same score.

An unfinished candidate may reveal a signature that no completed row has
shown. Such unrevealed groups must also be excluded before stopping, but both
their passing-test weight and their membership are unknown.
For each nonempty block, choose an upper bound
\(\overline P_b\in\{0,\ldots,T\}\) on the largest passing-test weight
among its compatible signatures that are not already in \(\mathcal K\):
\begin{equation}
 P_b^{\mathrm{new}}
    =\max_{v\in\Omega_b\setminus\mathcal K}P(v).
 \label{eq:cpe-new-pass}
\end{equation}
The set \(\Omega_b\setminus\mathcal K\) keeps signatures consistent
with the block's observations and removes those already revealed by
completed candidates. The quantity \(P_b^{\mathrm{new}}\) is the exact
maximum passing-test weight among these remaining signatures; the chosen
upper bound need only satisfy \(\overline P_b\geq P_b^{\mathrm{new}}\).
If this set is empty, the block cannot produce an unrevealed group and can
be omitted from this part of the stopping check. A simple upper bound
counts every unqueried test as a pass:
\begin{equation}
 \overline P_b^{\mathrm{coarse}}
   =\sum_{j\in J_b}t_jf_b(j)+\sum_{j\notin J_b}t_j.
 \label{eq:cpe-coarse-pass}
\end{equation}
The first sum adds \(t_j\) for each observed pass, since
\(f_b(j)=1\), and zero for each observed failure. The second sum adds the
full weight of every unqueried test, as if all of them passed. Their sum
is therefore an optimistic passing-test weight based only on the block's
observations. This optimistic bound remains valid even if its maximizing completion
is already a revealed signature. CPE uses the sharper choice
\(\overline P_b=P_b^{\mathrm{new}}\): it excludes revealed signatures and
computes the maximum exactly using Appendix~\ref{app:cpe-missing}, without
enumerating the full binary space. The coarse choice is retained for the
internal controls. The chosen passing-weight bound is combined with the
block's candidate weight and earliest index:
\begin{equation}
 U_b=\phi\bigl(\overline P_b,w(R_b)\bigr),
 \qquad
 a_b=\min R_b .
 \label{eq:cpe-unseen-bound}
\end{equation}
To obtain \(U_b\), the scorer \(\phi\) uses passing-test weight
\(\overline P_b\) and treats all rows in \(R_b\) as supporters of a single
unrevealed signature, for total weight \(w(R_b)\). Every occurrence of an
unrevealed signature compatible with this block must belong to it, because distinct
blocks have disjoint compatible domains. Its passing-test weight and
support cannot exceed these inputs, so monotonicity makes \(U_b\) an
upper score. The smallest row index \(a_b\) likewise bounds its earliest
member from below. These score and index bounds are used to exclude
unrevealed competitors. A sharper bound may allow earlier stopping;
both bounds preserve the stopping guarantee.

\subsection{When the selected candidate is determined}
\label{sec:cpe-stop}

After at least one candidate has been completed, choose the revealed
group with the highest guaranteed score, breaking a tie by its earliest
confirmed member:
\begin{equation}
 \widehat v=\mathop{\arg\min}_{v\in\mathcal K}(-L_v,c_v),
 \qquad \ell=L_{\widehat v},\quad i=c_{\widehat v}.
 \label{eq:cpe-incumbent}
\end{equation}
Minimizing \(-L_v\) over \(v\in\mathcal K\) selects the revealed
group with the largest guaranteed score; \(c_v\) is compared only when
these scores tie, preferring the smaller confirmed index. The selected
signature \(\widehat v\) is the current leader, called the incumbent in
Figure~\ref{fig:trace}. Its guaranteed score \(\ell\) and earliest
confirmed member \(i\) form the baseline \((\ell,i)\) against which
each competitor is tested. Another revealed signature uses
\((U_v,a_v)\), and a possible unrevealed signature uses its block's pair
\((U_b,a_b)\). Writing either pair as \((U,a)\), retain the competitor
when its bounds satisfy
\begin{equation}
 U>\ell\quad\text{or}\quad(U=\ell\ \text{and}\ a<i).
 \label{eq:cpe-threat}
\end{equation}
The first case, \(U>\ell\), allows a score above the leader's guaranteed
score. The second requires both \(U=\ell\) and \(a<i\): the competitor's
upper score only reaches \(\ell\), but its earliest possible member could
win a tie by preceding \(i\). Either case is sufficient to retain the
competitor. We call these \emph{remaining competitors}: the current bounds
have not excluded them. The condition does not assert that a winning
completion is realizable. A competitor whose upper score is below
\(\ell\), or can only tie without an earlier index, can already be
discarded by these bounds.

A separate check concerns the leading group itself. An unfinished
candidate earlier than \(i\) may still share \(\widehat v\), changing
the returned program without changing the winning signature. We can
return \(i\) only after such earlier members have been ruled out,
equivalently when \(a_{\widehat v}=c_{\widehat v}=i\).
Theorem~\ref{thm:cpe-stop} proves that excluding every remaining competitor
and determining the leading group's earliest member fixes both required
outputs.

\begin{figure*}[t]
\centering
\includegraphics[width=\textwidth]{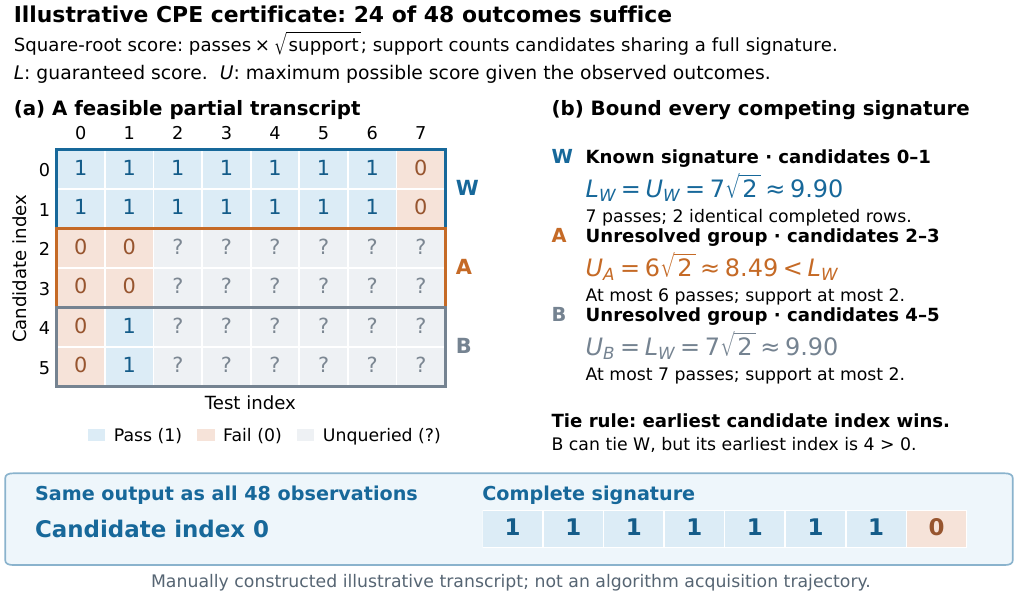}
\caption{\textbf{Why unqueried outcomes can remain unknown.}
This hand-constructed, unit-weight example uses the CodeT score to isolate the stopping argument. Rows 0--1 reveal signature $11111110$ with score $7\sqrt2$. The unfinished block A (rows 2--3) can score at most $6\sqrt2$; block B (rows 4--5) can at most tie $7\sqrt2$, but its earliest candidate comes after 0. Both blocks fail the first test, so neither can add an earlier member to the winning signature. The guaranteed score $L$, upper score $U$, and earliest-index tie rule therefore certify candidate 0 and its full signature after only 24 of 48 outcomes. This is a constructed transcript; Figure~\ref{fig:trace} provides a measured-workload counterpart.}
\label{fig:certificate}
\end{figure*}

\paragraph{A certificate using half the matrix.}
Figure~\ref{fig:certificate} uses the CodeT score for six candidates and eight tests with unit weights. Suppose rows
0 and 1 have been fully revealed as \(11111110\).
For the four remaining rows, only the first two coordinates are known:
rows 2 and 3 start with \(00\), and rows 4 and 5 start with \(01\).
No unfinished row can join the revealed group, so its score is
\(7\sqrt2\) and its earliest member is 0. The two unfinished blocks have
upper bounds \(6\sqrt2\) and \(7\sqrt2\), respectively. The second block can
at most tie the revealed group and has a later earliest candidate.
The certificate therefore returns row 0 after \(16+8=24\) of the
48 entries have been revealed. This constructed transcript isolates the stopping argument; the recorded
trajectory in Section~\ref{sec:cpe-recorded-example} shows the executed policy.

The same partial transcript also certifies row 0 for every supported
scorer. Its revealed group has \((P,C)=(7,2)\), while the unfinished
blocks have coordinatewise upper inputs \((6,2)\) and \((7,2)\).
Monotonicity gives \(\phi(6,2)\leq\phi(7,2)\); either block can at most
tie the revealed group's score, and its earliest candidate comes after
0. Thus this 24-of-48 certificate applies throughout the scoring family.
The three-program example in the introduction uses its stated
square-root score to obtain its particular six-query stopping point.

\subsection{Choosing the next executions}
\label{sec:cpe-schedule}

The stopping condition tells us when enough information has been
collected. The execution schedule chooses where to collect the next
information, with the aim of reaching that condition using fewer
executions. A \emph{row action} queries every remaining test of one
candidate and moves it to its signature group. A \emph{column action}
chooses one unqueried test of a block, queries it for every row in that
block, and separates the pass and fail outcomes into two child blocks.
If a child has no unknown coordinates, all its rows become completed
members of its signature. Repeated requests are served from the
observation cache.

Algorithm~\ref{alg:cpe-partition} gives the complete CPE procedure.
It first completes candidate 0 to obtain a complete signature and a
guaranteed score. While competitors remain, it selects the one with the
largest upper score, breaking ties by the earliest possible index.
A revealed competitor points to unfinished rows that might still join
its group; an unrevealed competitor already identifies an unfinished block.
The implementation selects the compatible block with the most rows,
breaking ties by its earliest row. A one-row block is completed directly;
otherwise the policy performs a column action.

\begin{algorithm}[t]
\caption{Certified Partial Execution (CPE)}
\label{alg:cpe-partition}
\small
\begin{algorithmic}[1]
\Require Query access to fixed outcomes $E$, positive weights, scorer $\phi$, seeded test order
\Ensure Reference candidate index and complete signature
\If{$m=0$}
  \State \Return $(0,())$
\EndIf
\State Initialize the outcome cache and one unfinished block $R_b=I$
\State Complete candidate $0$; update cached outcomes and groups
\While{true}
  \State Bound scores using the sharper unrevealed-signature bound
  \State Choose current leader $\widehat v$, guaranteed score $\ell$, and confirmed index $i$ by \eqref{eq:cpe-incumbent}
  \State Keep competitors whose bounds allow a higher score or an earlier-index tie by \eqref{eq:cpe-threat}
  \If{no remaining competitor and $a_{\widehat v}=i$}
    \State \Return $(i,\widehat v)$
  \ElsIf{no remaining competitor}
    \State Complete the earliest unfinished candidate that could join $\widehat v$
  \Else
    \State Choose the remaining competitor with greatest $U$, then smallest $a$
    \State Select its compatible block $b$ with most rows, breaking ties by earliest candidate
    \If{$|R_b|=1$}
      \State Query the candidate's remaining tests
    \Else
      \State Choose an unqueried test $j\notin J_b$ using completed rows and \eqref{eq:cpe-column}
      \State Query $(k,j)$ for every $k\in R_b$; split $b$ into pass and fail blocks
    \EndIf
  \EndIf
  \State Move fully observed rows into their signature groups
  \State Update cached outcomes and unfinished blocks
\EndWhile
\end{algorithmic}
\end{algorithm}

CPE chooses the next test from observations already available. Let
\(v_0\) be candidate 0's complete signature, obtained during
initialization, with \(v_{0j}=E_{0j}\). Let
\(\chi_b=\mathbf 1\{v_0\in\Omega_b\}\) indicate whether that signature
agrees with the chosen block's observed outcomes, and let \(r_j\) be test
\(j\)'s rank in a fixed seeded permutation. The test priority is
\begin{equation}
 j^\star=\mathop{\arg\min}_{j\notin J_b}
       \bigl(-\chi_b(1-v_{0j}),\,r_j\bigr).
 \label{eq:cpe-column}
\end{equation}
The restriction \(j\notin J_b\) excludes tests already queried for this
block. If \(\chi_b=1\), the first component is \(-1\) for a test that
candidate 0 failed and zero for one it passed. Minimizing the pair
therefore checks failed tests first and uses the fixed rank \(r_j\) to
break ties. If \(\chi_b=0\), every first component is zero and the seeded
order alone selects the test. The unknown outcomes of the unfinished
candidates are never used to choose it. This priority does not multiply
by candidate weights; those weights remain part of the score bounds.

This expression is equivalent, on states reached by CPE, to the shared
priority in the archived implementation. Only candidate 0 can remain a
completed candidate compatible with an unfinished block under this
schedule; Appendix~\ref{app:inherited-priorities} explains why. Hybrid
controls may have additional compatible completed rows and retain the
general expression in Appendix~\ref{app:cpe-policies}. The stopping
guarantee holds for any schedule that maintains the transcript invariants
and makes progress; CPE fixes the concrete acquisition rule above.

\section{Theoretical Analysis}
\label{sec:cpe-theory}

The following theorem establishes CPE's stopping guarantee for the
signature-group reference in Section~\ref{sec:cpe-contract}. Once the
checks succeed, every assignment to the unqueried entries that agrees
with the observations gives the same selected candidate and complete
signature.

\begin{cpetheorem}[Reference-preserving stopping]
\label{thm:cpe-stop}
Assume the transcript invariants in Section~\ref{sec:cpe-state}, a fixed
binary execution matrix, and a scoring function satisfying the conditions in
Section~\ref{sec:cpe-contract}. If no competitor satisfies
\eqref{eq:cpe-threat} and \(a_{\widehat v}=c_{\widehat v}\), then every
complete matrix consistent with the transcript has
\(\operatorname{Ref}(E)=(i,\widehat v)\).
\end{cpetheorem}

\paragraph{Why the certificate is sufficient.}
The current leader's actual score is at least \(\ell\).
Each revealed competitor has score at most its bound for a revealed group;
each unrevealed competitor has score at most its block upper bound.
Its earliest actual member cannot precede the corresponding earliest possible
index. Excluding every competitor satisfying~\eqref{eq:cpe-threat} therefore
rules out both a larger score and a winning tie. The check on the earliest member ensures that the returned row
is the earliest member of the winning signature. The detailed proof is in
Appendix~\ref{app:cpe-correctness}. The certificate is sufficient for every completion compatible with the
observed outcomes.

\begin{cpeproposition}[Termination and worst-case query cost]
\label{prop:cpe-query}
Algorithm~\ref{alg:cpe-partition} terminates after at most \(nm\) distinct
execution queries and returns \(\operatorname{Ref}(E)\).
For the CodeT-score target, this worst-case query bound cannot be improved
for all fixed binary matrices: on the all-zero matrix, any exact algorithm
in this coordinate-query model that returns both the selected index and
its complete signature must reveal all \(nm\) entries.
\end{cpeproposition}

The upper bound follows because every unfinished action reveals a new
entry and no entry is queried twice. The lower bound follows by changing
one unqueried entry of the all-zero matrix to one: this changes either
the winning candidate or the returned candidate's signature.
Appendix~\ref{app:cpe-termination} gives the complete argument.
Thus the executions that can be omitted depend on the particular table
of program--test outcomes. The experiments measure the complete verification stage to account
for the cost of maintaining bounds, dispatching batches, and isolating executions.

\newcommand{\CPEAppendixProofs}{%
\section{Correctness Details}
\label{app:cpe-correctness}

\subsection{Transcript invariants}

An action-boundary transcript consists of observed entries, completed
groups, and unfinished blocks. The proof uses four invariants.
\begin{enumerate}
 \item The nonempty sets \(D_v\), \(v\in\mathcal K\), and \(R_b\),
       \(b\in\mathcal B\), partition the candidate indices.
 \item Every row in \(D_v\) has been fully queried and equals \(v\).
       For every \(i\in R_b\), the set of observed coordinates is exactly
       \(J_b\), and their values equal \(f_b\).
 \item Every unfinished block has \(|J_b|<m\), and distinct unfinished
       blocks have disjoint domains \(\Omega_b\).
 \item Bounds and scheduling use only supplied weights, fixed tie choices,
       and the observed transcript, not entries of an unqueried reference
       matrix.
\end{enumerate}
Initially there is one block. Completing a row removes it from its block
and adds it to its actual complete-signature group. This does not change
any remaining block domain. A column action replaces a domain by its two
disjoint restrictions on a previously unknown coordinate. Empty children
are discarded; fully specified children are transferred to completed
groups. These operations preserve the invariants. Deleting the last row
of a block simply removes that block.

\begin{cpelemma}[Bounds for a revealed signature]
\label{lem:cpe-known}
For any matrix \(E'\) consistent with an action-boundary transcript and any
\(v\in\mathcal K\),
\[
 \begin{gathered}
 w(D_v)\leq C_{E'}(v)\leq w(D_v)+w(R(v)),\\
 a_{E'}(v)\geq a_v.
 \end{gathered}
\]
The support \(C_{E'}(v)\) is at least the confirmed weight \(w(D_v)\)
and at most that weight plus all compatible unfinished weight \(w(R(v))\).
The index bound says that the group's actual earliest member cannot
precede \(a_v\), the earliest index among confirmed and compatible
unfinished rows.
If \(a_v=c_v\), then \(a_{E'}(v)=c_v\).
Consequently \eqref{eq:cpe-known-bounds} bounds its actual reference score.
\end{cpelemma}

\begin{proof}
Every completed row in \(D_v\) has signature \(v\). A completed row in a
different group cannot support \(v\). An unfinished row can support \(v\)
only if its block's observed coordinates agree with \(v\), so it belongs
to \(R(v)\). Positive weights give the stated support interval.
Every member's index belongs to \(D_v\cup R(v)\), establishing the lower
bound on its earliest index. Because \(c_v\in D_v\), the earliest actual
index is also at most \(c_v\); when \(a_v=c_v\), these bounds coincide.
Monotonicity of \(\phi\) in its second argument yields the score interval.
\end{proof}

\begin{cpelemma}[Bounds for an unrevealed signature]
\label{lem:cpe-unseen}
Suppose a signature \(u\notin\mathcal K\) occurs in a matrix \(E'\)
consistent with the transcript. There is a unique unfinished block \(b\)
containing all its supporting rows, and
\[
 P(u)\leq\overline P_b,\qquad
 C_{E'}(u)\leq w(R_b),\qquad
 a_{E'}(u)\geq a_b.
\]
The three bounds state that \(u\)'s passing-test weight cannot exceed
\(\overline P_b\), its supporting candidate weight cannot exceed the
block's total weight \(w(R_b)\), and its earliest member cannot precede
the block's earliest index \(a_b\).
Hence \(s_{E'}(u)\leq U_b\).
\end{cpelemma}

\begin{proof}
No row supporting \(u\) is completed, because that would put \(u\) in
\(\mathcal K\). Any unfinished row with this signature lies in a block
whose domain contains \(u\). Distinct blocks have disjoint domains, so all
such rows lie in one block. The support and index inequalities follow
immediately. The pass inequality follows from the definition of
\(\overline P_b\), and the score inequality follows from coordinatewise
monotonicity.
\end{proof}

\begin{proof}[Proof of Theorem~\ref{thm:cpe-stop}]
Fix any consistent matrix \(E'\). By Lemma~\ref{lem:cpe-known}, the
current leader has score at least \(\ell\), and the check on the earliest member
gives \(a_{E'}(\widehat v)=i\).
For any other occurring signature \(u\), apply
Lemma~\ref{lem:cpe-known} if \(u\in\mathcal K\) and
Lemma~\ref{lem:cpe-unseen} otherwise. Let \((U,a)\) be its pair of bounds.
Since this competitor has been excluded by~\eqref{eq:cpe-threat}, either \(U<\ell\), or \(U=\ell\) and
\(a\geq i\). In the first case its actual score is strictly smaller than
the current leader's actual score. In the second case its score
cannot exceed \(\ell\), and its earliest actual index cannot precede \(i\).
An equal earliest actual index is impossible for two distinct signatures,
because a candidate row has only one signature. Thus \(u\) cannot precede
\(\widehat v\) in the reference ordering.
The candidate index and signature returned by the algorithm therefore
equal \(\operatorname{Ref}(E')\). Since \(E'\) was arbitrary, the conclusion
holds for every consistent completion.
\end{proof}

\subsection{Computing the largest passing weight among unrevealed signatures}
\label{app:cpe-missing}

The sharper bound computes the largest total passing-test weight among
compatible signatures not already in \(\mathcal K\), namely
\(P_b^{\mathrm{new}}\) in~\eqref{eq:cpe-new-pass}. It need not enumerate
all \(2^{m-|J_b|}\) completions of a block. Once this passing-weight bound
is found, \eqref{eq:cpe-unseen-bound} combines it with the block's maximum
candidate support to bound the group score.

\paragraph{Unit test weights.}
Let \(r=m-|J_b|\), and let
\(p_0=\sum_{j\in J_b}f_b(j)\).
For \(d=0,\ldots,r\), let \(B_d\) count the distinct signatures in
\(\mathcal K\cap\Omega_b\) having exactly \(d\) zero bits among the
unqueried coordinates. There are \(\binom rd\) possible signatures with
that many zero bits. Consider these possibilities in layers: no unknown
test fails, one fails, two fail, and so on. If any layer contains an
unrevealed signature, define
\[
 d^\star=\min\{d:B_d<\tbinom rd\}
\]
where \(d^\star\) identifies the first layer whose revealed count \(B_d\)
is smaller than its possible count \(\binom rd\). It is the fewest
failures on unqueried tests among compatible unrevealed signatures.
Because the layers are examined in decreasing order of passing count,
\(P_b^{\mathrm{new}}=p_0+r-d^\star\): this adds the \(p_0\) observed
passes to the maximum \(r-d^\star\) passes on unqueried tests.
If no such \(d\) exists, \(\Omega_b\setminus\mathcal K\) is empty.
Distinct completed rows sharing a signature count only once in \(B_d\).

\paragraph{Positive integer test weights.}
Order the \(r\) unqueried test weights as
\(q_1\leq\cdots\leq q_r\), with a deterministic tie order.
The all-passing completion has value
\(p_{\max}=\sum_{j\in J_b}t_jf_b(j)+\sum_{k=1}^rq_k\).
A subset \(Z\subseteq\{1,\ldots,r\}\) of zero coordinates reduces it by
\(\sum_{k\in Z}q_k\). Each compatible revealed signature blocks one such
subset. Finding \(P_b^{\mathrm{new}}\) is therefore equivalent to finding
the unblocked subset with minimum lost weight.

This calculation uses recorded signatures and test weights; it makes no
new execution queries. The implementation performs best-first traversal
of a subset tree.
The root is the empty subset. From a nonempty subset \(Z\) with largest
element \(k<r\), its children are
\(Z\cup\{k+1\}\) and
\((Z\setminus\{k\})\cup\{k+1\}\); the empty root has child \(\{1\}\)
when \(r>0\).
Every nonempty subset has a unique parent: remove its largest element
\(k\) when \(k-1\) is present, and otherwise replace \(k\) by \(k-1\);
the parent of \(\{1\}\) is empty. Both edge types have nonnegative cost
increments because the \(q_k\) are positive and sorted.
A min-heap traversal therefore pops subsets in nondecreasing lost
weight. The first unblocked subset is optimal. If \(B\) compatible
signatures are blocked, at most \(B+1\) subsets are popped before finding
an unblocked one; if every subset is blocked, traversal exhausts the tree
and reports that no unrevealed signature is possible.
This is an exact bound over the mask-compatible binary signatures,
not a claim that every such signature is attainable by a particular
program generator.

\subsection{Why indices and arithmetic cannot be dropped}
\label{app:cpe-arithmetic}

\paragraph{A score tie can still change the selected candidate.}
Under the CodeT score, take five rows and two unit-weight tests. Suppose row 0 is revealed as
\((1,0)\), row 1 as \((1,1)\), and rows 2--4 remain unqueried.
The current lower score of row 1's signature is \(2\).
The upper score of row 0's signature is also \(2\), because the latter
could have four members in total.
Every unrevealed signature has at most one passing test and at most three
supporting rows, giving a sharper upper bound of at most \(\sqrt3<2\).
If rows 2--4 all equal \((1,0)\), the exhaustive reference breaks the
score tie in favor of row 0. A stopping rule that tests only whether a
competitor has \emph{strictly greater} upper score is therefore incorrect.
Condition~\eqref{eq:cpe-threat} retains this competitor.

The separate check on the earliest member covers the case in which an earlier
unfinished row could join the current leader's signature itself.
For example, under a general row-revelation schedule, a completed later
row may reveal the winning signature before its earlier identical row
is completed. The winning signature alone then does not certify the
returned candidate index.
The frozen policies complete the earliest row of their selected block;
the explicit check nevertheless makes the certificate valid without
depending on that scheduling convention.

\paragraph{Equivalent real scores can differ as machine scores.}
For the CodeT score, consider one signature with \(P=1,C=18\), and another with \(P=3,C=2\).
Both have integer squared score \(P^2C=18\).
In a Python 3.12.16 / glibc 2.41 check, however,
\[
 \begin{aligned}
 \texttt{sqrt}(18)&=4.242640687119285,\\
 3\,\texttt{sqrt}(2)&=4.242640687119286.
 \end{aligned}
\]
The computed score \(3\,\texttt{sqrt}(2)\) is larger than
\(\texttt{sqrt}(18)\), so the floating-point comparison ranks the second
group above the first without invoking the index tie rule.
The same comparison holds for the checked \(\texttt{**0.5}\) path.
With eighteen copies of \((1,0,0)\) preceding two copies of \((1,1,1)\),
the integer-squared reference selects the first group by index,
whereas these floating-point paths select the second group.
The exact reference arithmetic therefore matters.
This numerical check is an illustration on the stated runtime, not a
certification of every platform or of the archived execution environment.
The theorem relies on the explicit finite, coordinatewise-monotone
scorer contract and claims decision preservation, not preservation of an
unevaluated final group score.

\subsection{Termination and the all-zero lower bound}
\label{app:cpe-termination}

\begin{proof}[Proof of Proposition~\ref{prop:cpe-query}]
For \(m=0\), the empty signature identifies the result immediately.
Otherwise the initial row action is valid because \(n\geq1\).
If no competitor remains but the earliest member is still uncertain,
an earlier compatible unfinished row exists and can be completed.
A remaining competitor representing an unrevealed signature identifies a
nonempty block. If a remaining competitor with a revealed signature had
no compatible unfinished rows, its upper and lower scores would be equal
and its earliest possible and confirmed indices would coincide. By the
definition of the current leader, such an exact competitor would
already have been excluded by~\eqref{eq:cpe-threat}. Thus every selected
competitor has unfinished rows to query.

Every unfinished block has at least one unknown coordinate. Completing
one of its rows reveals at least one new entry. A column action chooses
an unknown coordinate and reveals a new entry for each row of a nonempty
block. The observation cache prevents duplicate execution queries.
There can consequently be at most \(nm\) distinct queries.
If every row becomes complete, all scores and earliest indices are exact,
so the stopping test succeeds. The algorithm must therefore terminate,
and Theorem~\ref{thm:cpe-stop} proves its returned decision.

For the lower bound, assume \(m>0\) and consider the all-zero matrix.
The CodeT-score reference returns candidate 0 and the all-zero signature.
Suppose an exact algorithm stops with some entry \((i,j)\) unqueried.
Change only that entry to one. The observed transcript is unchanged.
If \(i>0\), row \(i\) now has a signature with positive score, while every
other signature has score zero, so the selected candidate changes to \(i\).
If \(i=0\), the selected candidate's full signature changes.
Thus the required output differs for two matrices consistent with the
same transcript, contradicting exactness.
This argument uses \(\phi(0,c)=0\) and \(\phi(p,c)>0\) for \(p>0\), as
satisfied by the CodeT-score functions on finite positive integer inputs.
The \(m=0\) case has zero queries and is immediate.
\end{proof}

\subsection{Default algorithm and alternative execution configurations}
\label{app:cpe-policies}

CPE and the internal execution variants initialize by completing candidate 0. They use
Algorithm~\ref{alg:cpe-partition} to select the current leader, order
the remaining competitors, choose a compatible block, and check the
leading group's earliest member. They use the same cache and the same
shared column priority in~\eqref{eq:cpe-shared-column}. The column permutation is
produced by Python's \texttt{random.Random(seed).shuffle}. The main timed
runs and original development replay use seed 0; the five-seed replay
studies use their reported seeds 0--4. No hidden execution outcomes are
used to choose the order. Within a selected block, a row
action always completes its earliest candidate. A one-row block is
completed directly.

The row-completion variant (\textsc{Rows}) performs a row action on every selected block.
The default CPE algorithm performs a column action whenever that block has at least
two rows. Both use the sharper unrevealed-signature bound. Thus they differ
only in their acquisition schedule within the common implementation.

\paragraph{Shared column priority.}
To choose a test for the selected unfinished block, the schedule uses
completed candidates whose full signatures agree with that block's
observed outcomes. These completed candidates provide known responses on
the block's unqueried tests. Let
\(h=\sum_{v\in\mathcal K\cap\Omega_b}|D_v|\) be their number and
\(h_j=\sum_{v\in\mathcal K\cap\Omega_b}|D_v|v_j\) count how many pass
test \(j\). The other \(h-h_j\) fail it. The implementation minimizes
the following tuple, comparing its components in order:
\begin{equation}
 \bigl(-\min\{h_j,h-h_j\},\;-(h-h_j),\;r_j\bigr)
 \quad\text{over }j\notin J_b,
 \label{eq:cpe-shared-column}
\end{equation}
The restriction \(j\notin J_b\) considers only tests not yet queried
for this block. For each eligible test, \(h_j\) and \(h-h_j\) count
passing and failing compatible completed candidates, so their minimum
is the size of the smaller side. The first component therefore favors
the most even split of these reference candidates, following the
balanced-split idea of generalized binary search~\citep{nowak2011}.
Only when this component ties does the second favor more observed
failures; only when both tie does the smaller \(r_j\), the test's rank
in a fixed seeded permutation, decide. The negative signs make the first
two quantities larger-is-better within the minimization. These are
unweighted row counts even when the score bounds use multiplicity weights.

For the default CPE schedule, this rule reduces to
\eqref{eq:cpe-column}; its balanced-split term is always zero.
The hybrid variants can complete additional candidates inside an
unfinished block, so their balanced term need not tie.

\paragraph{Hybrid variants.}
The hybrid policy associates an integer action counter \(q_b\) with each
block, initially zero. For a selected block with at least two rows, it
completes the earliest row if
\[
 (q_b>0\ \text{and}\ q_b\equiv0\pmod4)
 \quad\text{or}\quad m-|J_b|\leq |R_b|.
\]
Either condition suffices to trigger a row action.
The first condition periodically completes a candidate when the action
counter reaches a positive multiple of four. The second compares the
number of new entries required by the two actions: completing one row
needs \(m-|J_b|\) queries, while testing a column across the block needs
\(|R_b|\) queries. Under this second condition, obtaining a complete
signature costs no more logical queries than a column action.

This hybrid row action increments \(q_b\). Otherwise it performs a column
action, and each surviving child inherits counter \(q_b+1\). The counter
therefore includes these hybrid row actions; it is not simply a count of
queried columns. Initialization, one-row completion, and completion to determine the earliest member do not increment it. The probe-interval parameter is the
positive integer 4 in every reported hybrid configuration.
\textsc{Hybrid-C} uses the coarse bound; the development-only
\textsc{Hybrid-S} uses the sharper bound. The saved-matrix row/coarse and
partition/coarse ablations alter the bound choice without changing their
corresponding schedules.
}


\section{Experiments}
\label{sec:experiments}

We evaluate three questions after the candidate programs and generated tests have been fixed. Table~\ref{tab:selection} compares query efficiency and output preservation under a common score. Table~\ref{tab:generality} tests whether the same CPE algorithm can preserve the exhaustive output of different supported scores. Table~\ref{tab:main-results} measures verification time in a common four-worker executor. In all three, CPE denotes Algorithm~\ref{alg:cpe-partition} with its partition schedule and sharper bound. The scoring rule is fixed within each comparison; the generality study changes only that supplied rule. Internal execution variants are examined separately in Appendix~\ref{app:configuration-controls}.

\subsection{Workloads and measurement}

\paragraph{Fixed evaluation inputs.}
The main evaluation contains 12 distinct tasks: six from HumanEval~\citep{humaneval2021} and six from the sanitized MBPP inputs distributed in the B4 replication archive~\citep{mbpp2021,b4_2024,b4data2024}. The archived generators are CodeGen 16B Python monolingual and the original StarCoder, with one generator assigned to each task. Task selection uses a fixed hash ordering and excludes all 63 task identities previously seen in development, regardless of generator. Candidates and tests are selected by a fixed content-hash rule and restored to their original first-occurrence order. Preserving candidate order fixes the indices used to break score ties. Each evaluated instance has 32 distinct candidates and at most 48 distinct generated tests. One selected instance has no tests; it remains in every reported main-evaluation aggregate. 

\paragraph{Saved-matrix comparisons.}
The query-efficiency and scoring-generality tables use the same 77 nonempty historical development matrices from 40 source problems, with unit weights and 93,392 candidate--test pairs in total. Each queried outcome is exposed from a saved matrix only when requested. Randomized policies use seeds 0--4; totals average the five seed-specific passes over all matrices, while disagreement counts retain all 385 decisions. Deterministic policies produce 77 decisions. These replays measure logical queries. The separate 12-task study measures actual verification time.

\paragraph{Reference and main algorithm.}
\textsc{Full} evaluates the entire matrix and applies the fixed square-root consensus score and stable index tie break~\citep{codet2023}. CPE uses the same scorer and execution interface, selecting outcomes through the partition algorithm. Both use unit weights for distinct candidates and tests in the main evaluation. The original experiment also measured a row-completion configuration and a hybrid configuration with coarse bounds; their definitions and complete results appear in Appendix~\ref{app:configuration-controls}.

The score bounds require the computed score to remain nondecreasing when either passing-test weight or candidate support increases. We check this numerical requirement in a separate CPU audit of the archived \texttt{b4\_float} scorer. The audit covers the main workloads' full integer domain, $0\le p\le48$ and $1\le c\le32$, including inputs used only when evaluating bounds. All 1,568 values are finite and nonnegative, and all 3,055 adjacent monotonicity inequalities pass on CPython~3.12.16 with glibc~2.41. The numerical audit recorded the script, runtime, and source hash.

\paragraph{Execution and accounting.}
Every run uses four persistent workers in the same Modal container allocation of four CPUs and 8~GiB RAM, with Python~3.12 and a 0.25-second cell timeout. Each executable cell runs in a fresh fork from a worker that caches compiled candidate code but does not execute candidate code itself. A cell passes when the candidate and its single assertion finish normally under the common execution contract; Appendix~\ref{app:execution-contract} specifies rejection, exceptions, timeouts, and environment transformations. All methods use the same dispatcher, which assigns available tasks to idle workers. A partial method submits only the cells required by its current action, without speculative execution. Each method starts its own worker pool. Wall time includes source preparation, preflight checks, compilation, startup, execution, IPC, selector work, and cleanup. It excludes model generation, container provisioning, pre-arm module imports, post-run audits, and result serialization.

For each task and method, we measure two repetitions. The first method order is fixed by the task hash, and the second reverses it. The resulting 96 runs are repeated measurements on 12 tasks. We first average the two wall times for each task and method, then sum these task means. A reported saving relative to a reference method is one minus the evaluated method's summed task-mean time divided by the reference method's summed task-mean time. We report both logical queries and physical child executions: preflight-rejected cells count as queries but do not launch a child. Both counts agree between repetitions for every main-evaluation task and method.

\paragraph{Evaluation design.}
The four execution configurations and evaluation inputs were fixed before the runs. The original comparison designated the hybrid/coarse configuration as primary. The present emphasis on the partition algorithm was chosen descriptively after comparing those fixed configurations. Appendix~\ref{app:configuration-controls} retains all four arms and their task-level results.

\subsection{A recorded certificate trajectory}
\label{sec:cpe-recorded-example}
\begin{figure*}[t]
\centering
\includegraphics[width=\textwidth]{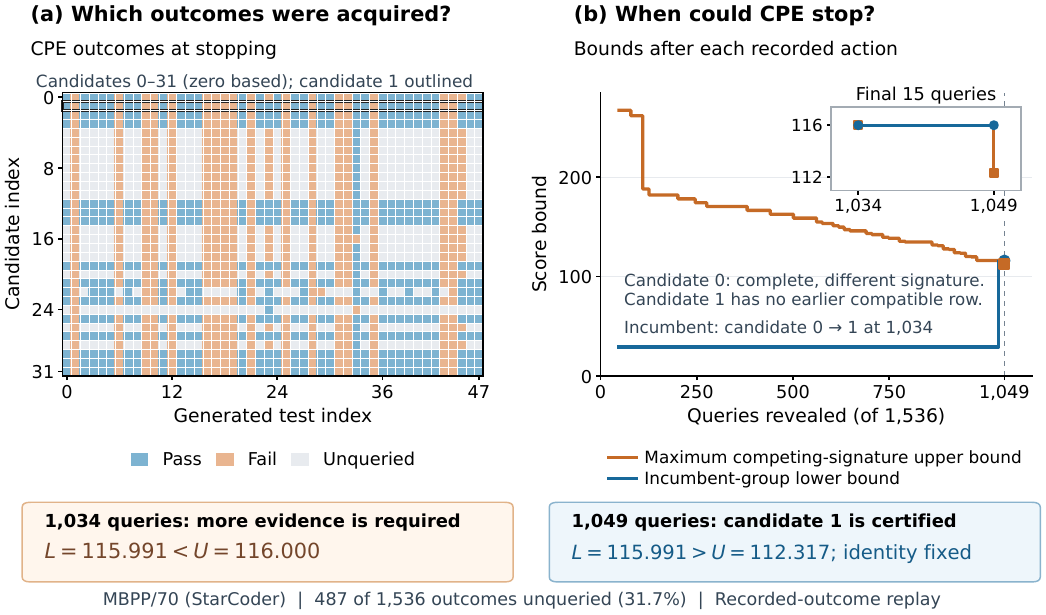}
\caption{\textbf{CPE: from acquired evidence to a certified output on a recorded task.}
StarCoder / MBPP 70 is the median query-saving nonempty main task. (a) The stopping-state matrix retains the original candidate and test order; gray cells are unqueried, and returned candidate 1 is outlined. (b) Guaranteed incumbent and maximum competing scores after each of the 67 recorded actions. The incumbent changes from candidate 0 to 1 at query 1,034, but its lower score $115.991$ remains below the competitor's upper score $116.000$. The final 15-query action lowers the latter to $112.317$. Candidate 0 has a different complete signature, so no earlier candidate can replace candidate 1 within its winning group. The same index and full signature as exhaustive execution are returned with 487 of 1,536 outcomes unqueried (31.7\%). All indices are zero based. These are action-boundary scores reconstructed from the original physical-run records, not new runtime measurements.}
\label{fig:trace}
\end{figure*}

Figure~\ref{fig:trace} follows \textsc{CPE} on the tuple-length request in Figure~\ref{fig:overview}. Section~\ref{sec:experiments} describes its measurement protocol. We choose this example descriptively as the median query-saving task among the 11 nonempty main-evaluation tasks. At 1,034 queries, the eventual winner's signature is fully revealed: it passes 31 tests and has 14 confirmed supporting candidates, giving a guaranteed score of $31\sqrt{14}\approx115.991$. Yet a competing signature, which passes 29 tests, could still have 16 supporters and hence an upper score of $29\sqrt{16}=116$. The observed bounds therefore do not yet exclude that competitor from overtaking the current leader. Stopping at this point would be premature. Querying one additional test for 15 candidates reduces that competitor's possible support to 15, lowering its upper score to $29\sqrt{15}\approx112.317$, below the leader's guaranteed score. Candidate 0, the only candidate with an earlier index than the selected candidate 1, already has a different complete signature. It cannot join the winning signature group, so the returned index is also fixed. The reference output is fixed after 1,049 queries, with 487 entries still unknown. On this task every query in the original physical runs launched a child execution. The plotted bounds are reconstructed from the sealed outcomes; the complete query order, all 67 actions, and the returned pair agree with both original repetitions.

\subsection{Query efficiency and output preservation}
\label{sec:selection}

Table~\ref{tab:selection} asks whether similar query expenditure can preserve the decision made after exhaustive execution. It fixes the square-root consensus score while changing how execution evidence is acquired. Every method returns a candidate and its complete supplied-test record. The two percentage-budget controls acquire a prefix of candidates or a sample of tests; the latter also pays for completing the selected candidate's record. Appendix~\ref{app:selection} specifies rounding, record completion, and the adapted stopping rule.

\begin{table*}[t]
\centering
\small
\setlength{\tabcolsep}{5pt}
\caption{\textbf{Query efficiency and output preservation under the same scoring rule.}
All methods use the square-root consensus score and the same candidate-index tie rule on 77 historical matrices from 40 source problems. Queries include completion of the returned candidate's test record. Query totals are averaged over seeds 0--4 for randomized policies. Changed outputs count disagreements in candidate index or complete record with exhaustive evaluation; denominators are 77 deterministic decisions or 385 repeated decisions. Guaranteed match refers to this exhaustive output under fixed outcomes. Test subsampling and the candidate prefix are local controls.}
\label{tab:selection}
\begin{tabularx}{\textwidth}{@{}Xrrrc@{}}
\toprule
Acquisition rule & Queries & Saved & Changed outputs & Guaranteed match \\
\midrule
Full~\citep{codet2023,codet_impl} & 93,392 & 0.00\% & 0/77 & Yes \\
Adaptive-Consistency, binary adaptation, .995~\citep{aggarwal2023ac} & 74,116 & 20.64\% & 5/77 & No \\
First 80\% of candidates & 75,890 & 18.74\% & 6/77 & No \\
Sample 80\% of tests, complete chosen record & 74,637 & 20.08\% & 28/385 & No \\
\textbf{CPE (ours)} & \textbf{73,043.6} & \textbf{21.79\%} & \textbf{0/385} & \textbf{Yes} \\
\bottomrule
\end{tabularx}
\par\smallskip
\begin{minipage}{\textwidth}\footnotesize
AC .995 is the closest aggregate-query setting among six explored thresholds and was selected after inspecting those totals. The comparison matches neither each task's query budget nor measured wall time.
\end{minipage}
\end{table*}

We adapt Adaptive-Consistency (AC)~\citep{aggarwal2023ac} to process the fixed programs in their archived order. After each completed row, it estimates confidence in the majority pass/fail outcome on each test. When the geometric mean of those confidences exceeds a threshold, it applies the fixed score to the observed rows. This uses binary outcomes on all supplied tests in place of the original output comparisons during generation. Of six explored thresholds, .995 produces the closest aggregate query count to CPE on these matrices. This setting was selected after inspecting the totals.

At .995 the adapted rule uses 74,116 queries and changes five outputs. CPE uses 73,043.6 queries on average and changes none. CPE spends fewer queries on 46 matrices, more on 30, and the same number on one, comparing each matrix's five-seed mean with AC. The similar totals therefore reflect different allocations across problems. Sampling 80\% of tests and then completing the chosen row also costs slightly more in aggregate than CPE. It changes 28 of 385 decisions across 17 matrices. Completing a selected row provides its full record while leaving the earlier selection decision unchanged.

\paragraph{Why a stable majority can miss a change of leader.}
Consider the tuple-length example in Figure~\ref{fig:overview}. After 11 programs, 46 of 48 tests have unanimous outcomes. The adapted AC statistic reaches 0.9966, crossing .995 after 528 queries. Candidate 0's group leads with $29\sqrt{8}\approx82.02$, ahead of candidate 1's $31\sqrt{3}\approx53.69$. The remaining programs reverse the order. The two groups finish with 15 and 14 members, giving $29\sqrt{15}\approx112.32$ and $31\sqrt{14}\approx115.99$. Agreement on most individual tests left open how many programs would share each complete record. CPE resolves that question only as far as needed to certify candidate 1 after 1,049 queries. This was the sole disagreement at .995 on the 12 main inputs, where AC used 10,761 queries and CPE used 10,945. The change identifies a different program, without establishing which program better satisfies the request.

\subsection{Generality across scoring rules}
\label{sec:generality}

An application may prefer a different program-selection rule. CPE then preserves the exhaustive output of that chosen rule. Table~\ref{tab:generality} evaluates the four scoring functions introduced in Section~\ref{sec:cpe-contract}, using the same CPE algorithm, observation interface, and stopping certificate. Only the supplied scorer changes; different scores can induce different leaders, query trajectories, and stopping points. For each function, both the exhaustive reference and CPE call the same numerical scorer. A rule may ignore one of the two inputs while remaining nondecreasing in both.

\begin{table*}[t]
\centering
\small
\setlength{\tabcolsep}{5pt}
\caption{\textbf{Generality across scoring rules.}
The same CPE algorithm is applied to four prescribed monotone group scores on the same 77 historical matrices; only the scorer changes. Full and CPE use the score named in each row, with the same numerical implementation and tie rule. CPE query totals average seeds 0--4. Changed outputs compare CPE with that row's own exhaustive candidate and complete test record. The 385 repeated decisions per rule do not represent independent source problems.}
\label{tab:generality}
\begin{tabularx}{\textwidth}{@{}Xcrrrr@{}}
\toprule
Scoring rule & $\phi(P,C)$ & Full queries & CPE queries & Saved & Changed outputs \\
\midrule
Square-root consensus~\citep{codet2023,codet_impl} & $P\sqrt C$ & 93,392 & 73,043.6 & 21.79\% & 0/385 \\
MaxPass~\citep{b4_2024,b4repo2024} & $P$ & 93,392 & 71,881.6 & 23.03\% & 0/385 \\
Binary MBR-Exec~\citep{shi2022mbr,b4repo2024} & $C$ & 93,392 & 61,409.6 & 34.25\% & 0/385 \\
Hard product~\citep{menet2026testing} & $PC$ & 93,392 & 70,310.4 & 24.71\% & 0/385 \\
\bottomrule
\end{tabularx}
\end{table*}

CPE saves 21.79--34.25\% of aggregate queries and matches each rule's exhaustive candidate and complete record in all 385 repeated decisions. Different rules can select different programs on the same complete matrix. Each row therefore measures preservation of its own full decision. The four-rule comparison tests reuse of the certificate across the supported scoring family.

For each rule, CPE uses fewer aggregate queries at every tested seed than sampling 80\% of tests under that same rule. Those sampling controls change between 21 and 60 of 385 decisions per rule. Score-specific structure can permit further pruning, as the dedicated MaxPass control in Appendix~\ref{app:selection} illustrates. The four-rule study establishes reuse of the same certificate rather than optimal query allocation for each score.

\subsection{Measured verification time and exact agreement}

\begin{table}[t]
  \centering
  \small
  \setlength{\tabcolsep}{4pt}
  \caption{\textbf{Measured verification time and execution counts.} Full and CPE use the same square-root consensus score~\citep{codet2023,codet_impl}, tie rule, and four-worker executor on 12 tasks. Wall time sums per-task means over two repetitions and includes selection and execution-management costs. Queries include preflight-resolved outcomes, whereas Executed counts physical child runs. Counts sum one pass over the tasks and are identical in both repetitions. All 24 CPE runs preserve the reference candidate and complete test record.}
  \label{tab:main-results}
  \begin{tabular}{lrrr}
    \toprule
    Method & Wall (s) & Queries & Executed \\
    \midrule
    \textsc{Full} & 82.396 & 14,592 & 13,979 \\
    \textsc{CPE} (ours) & \textbf{62.959} & \textbf{10,945} & \textbf{10,346} \\
    \bottomrule
  \end{tabular}
\end{table}

All 96 runs in the original comparison completed. Each of CPE's 24 runs matched its paired exhaustive reference in both selected candidate index and complete pass signature, with no observed inconsistency in the queried cells. The internal variants' corresponding checks are reported with their results in Appendix~\ref{app:configuration-controls}. 

Table~\ref{tab:main-results} shows that \textsc{CPE} reduces physical executions by \textbf{25.99\%} and verification wall time by \textbf{23.59\%} relative to \textsc{Full}, corresponding to a speedup factor of $1.309$ (\textsc{Full}/\textsc{CPE}). Logical queries fall by 24.99\%, from 14,592 to 10,945. The physical reduction differs because preflight resolves 613 queries for \textsc{Full} and 599 for \textsc{CPE} without launching a child. The reductions are measured after paying the selector and execution-management costs.

The effect is not confined to one benchmark: the ratio of summed task-mean times gives reductions of 19.69\% on HumanEval and 27.20\% on sanitized MBPP. \textsc{CPE} has lower mean wall time than \textsc{Full} on 11 of 12 tasks. The exception against \textsc{Full} is the retained zero-test instance: every method performs zero cell executions, and startup and cleanup account for its small timing differences. The aggregate gain does not imply a speedup on every input. Appendix~\ref{app:experiment-details} reports every task's mean; the underlying experimental records retain both timing repetitions and all execution counts.

\begin{figure*}[t]
\centering
\includegraphics[width=\textwidth]{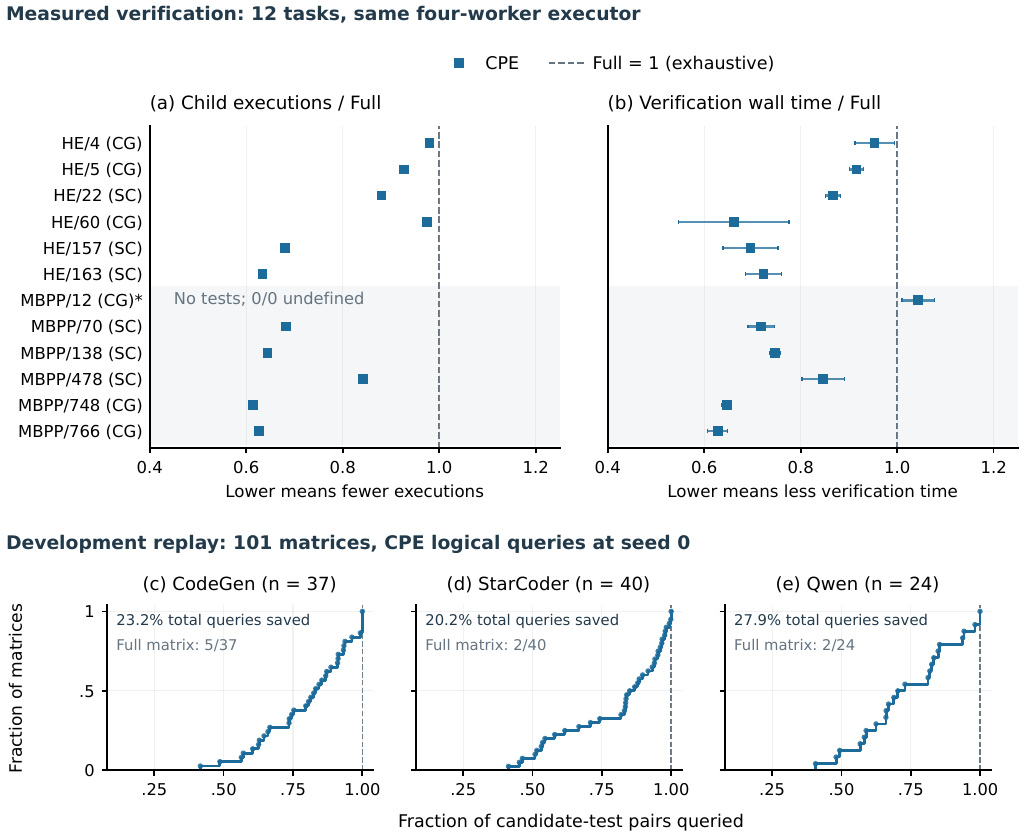}
\caption{\textbf{CPE's execution gains and query requirements across inputs.}
All panels use the square-root consensus score with the recorded input weights.
(a--b) All 12 main-evaluation tasks. Markers show CPE's execution count or mean wall time divided by the corresponding Full value. Timing lines span the two observations with the Full mean fixed; counts agree across repeats. MBPP/12 has no tests, so its execution ratio is undefined and its time measures setup and cleanup. CG, SC, and HE denote CodeGen, StarCoder, and HumanEval; shaded rows are MBPP.
(c--e) Empirical cumulative distributions of CPE's query fractions on all 101 complete development matrices at the original seed 0. At a horizontal value $x$, the vertical value is the fraction of matrices using at most $x$ of their full queries. The full-matrix counts are 5/37, 2/40, and 2/24. Three additional no-test CodeGen instances remain in the data. These are logical-query replays; panels (a--b) measure actual execution and time. The development facets share source tasks and have different input contracts. Internal-variant comparisons are given in Figure~\ref{fig:configuration-controls}.}
\label{fig:execution-evidence}
\label{fig:task-results}
\label{fig:query-breadth}
\end{figure*}

Figure~\ref{fig:execution-evidence}(a--b) divides CPE's execution count and mean wall time by the corresponding \textsc{Full} result for that task; a ratio below one indicates a reduction. Execution counts and wall times need not improve proportionally, because test costs, batch structure, and fixed execution overheads differ across tasks.

\paragraph{Where time is saved.}
The recorded dispatch-and-collection intervals decrease from 80.816 to 61.140 seconds between \textsc{Full} and \textsc{CPE}, while total worker-pool startup time is similar, 0.766 versus 0.750 seconds. For \textsc{CPE}, selector preparation and the remaining scheduler/other wall-time residual total 0.268 seconds. Recorded cell-duration totals decrease from 51.663 to 35.796 seconds. Cell-duration totals can overlap across workers; their accounting and the synthetic crash/watchdog convention are specified in Appendix~\ref{app:execution-contract}. The complete wall-time comparison includes both execution and scheduling costs.

\subsection{Query savings across development workloads}

To examine how many outcomes CPE needs across more inputs, we replay it on 77 complete historical task--model matrices and 24 Qwen2.5-Coder-3B-Instruct matrices~\citep{qwen25coder2024}. Each requested outcome is read from a saved matrix only when the selector asks for that cell. This counts logical queries without rerunning the generated code. These 101 matrices cover 63 distinct source tasks. The associated six-instance, four-worker development experiment measures execution costs separately. Appendix~\ref{app:experiment-details} gives its per-instance mean timings and input contracts.

Figure~\ref{fig:execution-evidence}(c--e) shows CPE's query fractions on all 101 complete development matrices at the original fixed seed 0. Relative to full evaluation, CPE reduces total cell queries by 23.2\% on CodeGen, 20.2\% on StarCoder, and 27.9\% on Qwen. The empirical cumulative curves show how many matrices can be certified within each query fraction, including the cases requiring every entry. These distributions describe the same algorithm across generators. The separate four-score study in Section~\ref{sec:generality} fixes this algorithm and changes its scoring input, using 77 historical matrices and seeds 0--4.

The internal configuration comparison holds the tighter bounds fixed between CPE and row completion, which isolates how observations are acquired. On the 12 main tasks, CPE reduces wall time by 20.23\% relative to that control. The hybrid/coarse configuration changes both scheduling and bound tightness. Appendix~\ref{app:configuration-controls} reports these complete comparisons, including inputs on which a different configuration is faster.

\newcommand{\ExperimentAppendix}{%
\section{Additional Experimental Details}
\label{app:experiment-details}

\subsection{Program-selection comparison protocol}
\label{app:selection}

The comparisons in Tables~\ref{tab:selection}--\ref{tab:generality} concern the execution needed to recover a fixed selector's output. They use the same ordered candidates and supplied tests and measure logical queries on saved outcomes. Program correctness depends on the chosen selector and tests; preserving its output inherits that result.

\paragraph{Shared interface and budget controls.}
A query reveals one pass/fail bit. Every policy returns the entire chosen record, so the test-subsampling control freezes its selection and pays for all remaining tests of the selected candidate. On each matrix with $m$ tests, the 80\% control samples the nearest integer to $0.8m$ without replacement, rounding half up with a minimum of one. It uses a common shuffled order for all candidates. Completion adds 615 queries to 74,022 initial queries across the 77 historical matrices. The candidate-prefix control rounds the same way and uses all tests. Query counts have no assumed conversion to elapsed time.

\paragraph{Stopping on confidence.}
Our binary adaptation of Adaptive-Consistency~\citep{aggarwal2023ac} uses the original ordered candidate pool. For each test let $a$ and $b$ be its observed pass and fail counts. With a uniform beta prior, the probability assigned to the current majority being more likely is $I_{1/2}(1+\min(a,b),1+\max(a,b))$, where $I$ is the regularized incomplete beta function. Tied counts give one half. The first row prefix with geometric mean strictly above the threshold triggers selection, with the full matrix as fallback. We verified these probabilities independently using binomial sums. The original method varies the generation budget and compares outputs on up to ten tests; our adaptation observes binary outcomes on all supplied tests in a fixed pool. The reported .995 threshold was selected after inspecting the total query counts of six explored thresholds, as the closest total to CPE. This is a descriptive comparison at similar aggregate query cost, without matching each task's budget or measuring AC wall time.

\paragraph{Supported scorers.}
We use the B4 repository's ranking components for the square-root score, MaxPass, and binary MBR-Exec~\citep{b4repo2024}. All-zero rows are retained and ties select the earliest candidate. Binary MBR-Exec groups identical pass/fail rows: two failures do not reveal whether the underlying program outputs agree~\citep{shi2022mbr}. With $p$ passes and $c$ identical rows, the three additional CPE-compatible scores are $p$, $c$, and $pc$. The product follows the hard formulation in Menet et al.~\citep{menet2026testing}, distinct from the released square-root rule. All four rules use the same partition schedule and certificate, with each compared against its own exhaustive output. Posterior, soft-agreement, and test-reweighting scores generally require information beyond $p$ and $c$ and need bounds appropriate to their objectives.

\paragraph{A score-specific exact control.}
MaxPass row pruning processes candidates in order. A later row cannot beat the incumbent once its passes plus the number of unqueried tests are at most the incumbent's pass count. Completing every new incumbent guarantees the selected record. Our local failure-first variant prioritizes tests failed by the incumbent, breaking remaining ties by a shuffled order. Across the same 77 matrices it uses 65,214 queries on average (30.17\% saved), compared with 71,881.6 (23.03\%) for generic CPE under MaxPass; both preserve its exhaustive output. This shortcut exploits a bound on each program's own pass count. It cannot be applied directly to a consensus score that also rewards group support, because a losing program can still support a winning group. CPE's cross-score guarantee does not imply that its schedule is query-optimal for every supported rule.

\paragraph{Reproduction.}
The retained experimental records include the observation interface, scorer mappings, per-seed predictions, query counts, independent checks, and original exploratory records. Tables~\ref{tab:selection}--\ref{tab:generality} present the fixed-selector comparisons relevant to this paper's execution claim; these records also retain the exploratory configurations. These are comparisons of selection and evidence acquisition on fixed inputs, not reproductions of complete code-generation pipelines.

\subsection{Internal execution configurations}
\label{app:configuration-controls}

CPE uses the partition schedule and the sharper unrevealed-signature bound. The row-completion variant (\textsc{Rows}) uses the same bounds but completes the earliest candidate in each selected block. This comparison changes only the acquisition schedule. The hybrid/coarse variant (\textsc{Hybrid-C}) interleaves row and block actions and uses the coarse bound, so it changes both schedule and bound tightness. The development-only \textsc{Hybrid-S} keeps the hybrid schedule and uses the sharper bound. Appendix~\ref{app:cpe-policies} specifies the actions and fixed parameters.

Table~\ref{tab:configuration-controls} retains all four arms of the original 12-task study. Their 96 runs include 24 Full runs, 24 CPE runs, and 48 runs of the two internal variants. Every one of the 72 partial-evaluation runs matches its checked reference candidate and complete signature. CPE's aggregate verification time is 20.23\% lower than the row-completion variant's, with 21.03\% fewer physical executions. It is faster than Rows on all 12 tasks and than Hybrid-C on nine; this does not establish an optimal schedule. Hybrid-C was the original primary arm and did not establish superiority over all prelisted controls. The decision to foreground the partition algorithm is the descriptive interpretation stated in Section~\ref{sec:experiments}.

\begin{table*}[t]
\centering
\small
\setlength{\tabcolsep}{5pt}
\caption{\textbf{Internal execution configurations under the same score.} The full original four-arm comparison on 12 tasks. Wall time sums per-task means over two repetitions; counts agree across repeats. All partial runs preserve the exhaustive candidate and complete record. Rows versus CPE isolates scheduling; Hybrid-C versus CPE changes scheduling and bound tightness together.}
\label{tab:configuration-controls}
\begin{tabular}{lllrrr}
\toprule
Configuration & Acquisition schedule & Unrevealed bound & Wall (s) & Queries & Executed \\
\midrule
Full & Exhaustive & --- & 82.396 & 14,592 & 13,979 \\
Rows & Row completion & Sharp & 78.921 & 13,685 & 13,102 \\
Hybrid-C & Row/block hybrid & Coarse & 73.649 & 12,363 & 11,790 \\
\textbf{CPE} & \textbf{Partition} & \textbf{Sharp} & \textbf{62.959} & \textbf{10,945} & \textbf{10,346} \\
\bottomrule
\end{tabular}
\end{table*}

\begin{figure*}[t]
\centering
\includegraphics[width=\textwidth]{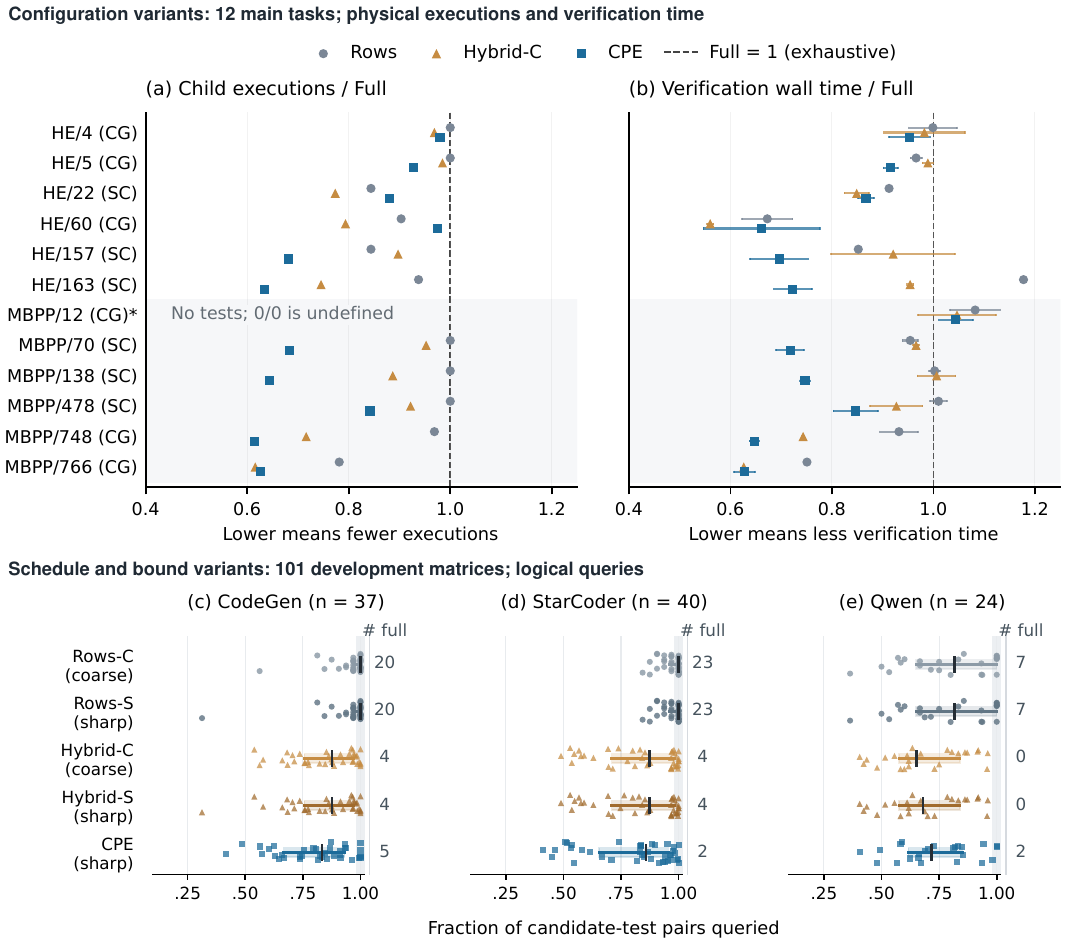}
\caption{\textbf{Controlled execution variants on all recorded workloads.}
All panels use the square-root consensus score with the recorded input weights.
(a--b) The 12 main tasks with each partial configuration divided by its paired Full result; thin timing lines span the two observations. (c--e) All 101 complete development matrices at seed 0. Rows-C and Rows-S are row-completion variants with coarse and sharper bounds; Hybrid-C and Hybrid-S are hybrid variants with coarse and sharper bounds; CPE is the default partition algorithm with sharper bounds. Points are query fractions, bars are interquartile ranges, ticks are medians, and counts identify full-matrix cases. These are local configurations of the common certificate. Task-level variation, including cases where an internal variant is faster or needs fewer queries, is retained.}
\label{fig:configuration-controls}
\end{figure*}

\subsection{Query-priority checks}
\label{sec:inherited-priorities}

The stopping certificate is independent of the query priority. We checked seven priorities within the same CPE partition engine on all 101 nonempty development matrices with seeds 0--4: fixed shuffled order, pure balanced splitting, total and additional failure coverage, adaptive random max--min Jaccard, cost-cognizant coverage, and the original CPE priority~\citep{nowak2011,rothermel2001,jiang2009,malishevsky2006}. All 3,535 policy--seed--matrix runs preserve the exhaustive candidate index and complete signature. Coverage and cost features use only already acquired observations. These local adaptations test the certificate under alternative acquisition choices; they are not independent reproductions of the cited testing systems. The original priority is not uniformly the most economical, and CPE makes no query-optimality claim.

The complete per-seed query results, adapters, frozen matrices, and recorded query orders are retained in the experimental records. The actual verification-time comparison remains Table~\ref{tab:main-results}.

\subsection{Effective partition priority}
\label{app:inherited-priorities}

The shared balanced-split expression~\eqref{eq:cpe-shared-column} in Section~\ref{app:cpe-policies} counts passing and failing completed candidates compatible with the unfinished block, and favors a larger minimum of those two counts~\citep{nowak2011}. Under the partition schedule, however, the only completed candidate that can remain compatible with an unfinished block is the initial candidate 0. A later row completion removes a singleton block, and a full-column completion removes a terminal child; their signatures cannot belong to any remaining block's disjoint domain. The earlier-member branch adds no exception: candidate 0 has no earlier index, and every other revealed signature has no compatible unfinished block. Thus the balanced-split score is always zero, and the pure balanced control makes the same query choices as fixed shuffled order for each seed.

The default CPE priority also contains a failure-count preference. In a block compatible with candidate 0, it prefers unqueried tests that candidate 0 failed and breaks remaining ties by the seeded order; in other blocks it uses the seeded order alone. The equality between pure balanced splitting and fixed order follows from this state structure, not from a second independent empirical gain. Hybrid schedules can expose additional compatible completed signatures, so this degeneracy need not hold for them. The archived seed-0 traces of the original priority match the preexisting recorded hashes on all 101 matrices.

\subsection{Boolean execution contract}
\label{app:execution-contract}

For the archived workloads, candidate source is the public task prompt
concatenated with the selected completion. Each test must parse as a single
Python \texttt{assert} containing a direct call to the task's entry-point
name. Both candidate and test must pass the fixed abstract syntax tree (AST)
checks and compile successfully. These checks restrict imports to an explicit module list,
reject designated dynamic-execution and I/O names, private attributes,
and bare or \texttt{BaseException} handlers. The executor source records their complete implementation,
including the exact lists.

Each admitted cell starts in a fresh child with a new execution namespace.
The compiled candidate is executed first, followed by the compiled assertion
in that same namespace, so candidate initialization is repeated for every
test. The worker parent only compiles and dispatches; it never executes
generated code. The supplied \texttt{print} builtin is a no-op, module
access uses the frozen wrappers, the hash seed is 0, and Python's random
generator is reset to seed 0 before each cell. These transformations apply
to both exhaustive and partial evaluation and jointly define the reference
execution contract.

An alarm limits candidate-plus-test execution to 0.25 seconds. The parent
has a separate 1.0-second child-response watchdog. The inherited resource
settings include a 768~MiB address-space limit, 32 file descriptors, no
core files or output-file growth, and the recorded CPU limits. Table~
\ref{tab:execution-contract} gives the outcome mapping. A pool or IPC
protocol error invalidates a run rather than silently becoming a valid
matrix entry. All reported main runs completed without such an error.
The proof is conditional on fixed outcomes under this contract;
queried-cell agreement with fresh full executions is its empirical check.
Cell durations normally measure the timed execution segment;
preflight rejections have duration zero. Synthetic crash/watchdog records
use the entire child-lifecycle wall duration. Durations may overlap across workers.

\begin{table*}[t]
\centering
\small
\caption{The common pass/fail rules and physical-execution accounting.
A logical query can be resolved without a child when preflight rejects its
candidate or test. Pool-worker startup is timed but is not a cell execution.}
\label{tab:execution-contract}
\begin{tabularx}{\textwidth}{Xcc}
\toprule
Observed outcome & Matrix entry & Counts a child execution? \\
\midrule
Candidate and assertion both finish normally & 1 & Yes \\
AST rejection or candidate/test compilation failure & 0 & No \\
Assertion failure or another execution exception & 0 & Yes \\
Cell alarm, child crash without a reply, or child-response watchdog & 0 & Yes \\
Pool or IPC protocol error & Run error & Not a valid result \\
\bottomrule
\end{tabularx}
\end{table*}

\subsection{Input provenance and reproducibility}

\paragraph{Historical archive.}
The historical inputs are drawn from the B4 authors' public replication data, DOI \nolinkurl{10.5281/zenodo.13737381}~\citep{b4data2024}. The record specifies CC-BY-4.0. Our copy of \texttt{data.zip} has 419,346,893 bytes and matches the published MD5 checksum \nolinkurl{f37aa511ab005c70d98883fb25c0fcfe}. The repository snapshot used in this study is commit \nolinkurl{ae5f83e42c817a42b6819fd154e20ba8dc8e6a71}. The archive's four relevant configurations are CodeGen and StarCoder on HumanEval and sanitized MBPP. B4 identifies these generators as the 16B Python monolingual CodeGen and original StarCoder~\citep{b4_2024}. Their file names record temperature 0.8, top-$p$ 0.95, 100 samples, and a \texttt{max300} generation setting. Our experiment does not regenerate these samples, and the historical model-weight revision is not recorded in our inputs.

The artifact name \texttt{b4\_float} identifies the floating-point CodeT-score expression in the historical reference implementation. The timing study uses this score with unit weights for distinct candidates and tests and a deterministic first-index tie rule. The B4 replication archive supplies the original generated candidates and tests~\citep{b4_2024,b4data2024}.

\paragraph{Main task selection.}
The archive provides 164 eligible HumanEval and 427 eligible sanitized-MBPP identities common to both archived generators. A task-identity hash split first reserved development and evaluation queues. The main evaluation takes the first six remaining identities per benchmark after excluding all development identities, alternating generators by rank. Selection is independent of execution outcomes. Content hashes cap candidates at 32 and tests at 48; the retained items are ordered by their first source occurrence. No selected task is replaced after execution. The fixed run plan allows no retries, uses a 900-second work budget with 15 seconds reserved for finalization, and has a 1,200-second outer timeout. Every main-evaluation run completed within that run.

The CPU image is Debian slim with Python~3.12 and NumPy~1.26.4; the recorded runtime is Python~3.12.16 on Linux with gVisor. Modal is requested to allocate four CPUs and 8~GiB RAM. A physical CPU model is not recorded, so we make no claim about a particular processor. The revealed signatures and query transcripts are checked against fresh exhaustive executions, including across repetitions, rather than against an old development matrix with a potentially different execution contract.

\paragraph{Fresh Qwen development inputs.}
The development generator is \texttt{Qwen/Qwen2.5-Coder-3B-Instruct}, model commit \nolinkurl{488639f1ff808d1d3d0ba301aef8c11461451ec5}. We sample 12 HumanEval and 12 original-MBPP tasks by identity hash. The original MBPP source is \texttt{mbpp.jsonl}, restricted to IDs 11--510; it is a different source version from the historical sanitized-MBPP inputs. We do not combine the two sources to make a generator-quality comparison.

Generation uses one NVIDIA H100 80GB HBM3, bfloat16 weights, scaled dot-product attention, PyTorch~2.5.1 with CUDA~12.4, and Transformers~4.46.3. For each task we sample 16 code completions of at most 384 new tokens, and four test completions of at most 256 new tokens, at temperature 0.9 and top-$p$ 0.95. The four test prompts request ordinary examples, boundary examples, duplicate-containing examples where applicable, and independently constructed simple examples; each requests eight assertions. Seeds are derived deterministically from the task hash. Syntactic and interface checks, AST deduplication, and a cap of 24 distinct assertions produce 6--16 distinct candidates and 5--24 distinct tests per task. Multiplicities of the retained candidates and tests are used as weights for these Qwen experiments.

For MBPP, the native entry-point name is identified from public test-call syntax, and the function header is extracted from the canonical AST with its body replaced by \texttt{pass}. Neither a canonical implementation body nor an official assertion is supplied to the generator or selector. The historical main-evaluation preparation decodes only task identifiers, public prompts, and entry-point metadata; its evaluation-only companion is not used by the selector.

The 24-task generation run records 213.061 seconds in generation calls and 37.531 seconds for model loading. Its original matrix-collection executor used one process per candidate row. These numbers are provenance, not a measured end-to-end speedup for the later four-worker partial executor. That later executor uses a fresh fork per cell; some previously saved matrices differ under the changed execution semantics. We therefore validate every later partial run against a fresh full reference under the same later semantics and do not use old-matrix agreement as its correctness criterion.

\paragraph{Mapping archived identifiers to the current presentation.}
The frozen run records retain their original bytes and internal arm identifiers. The default CPE algorithm was called CPE-Partition in earlier presentations. The identifiers map
\texttt{full4} to \textsc{Full}, \texttt{rows4} to \textsc{Rows},
\texttt{coarse4} to \textsc{Hybrid-C}, and \texttt{partition4} to
\textsc{CPE}. The development-only \texttt{hybrid4} arm is
\textsc{Hybrid-S}. In particular, \texttt{coarse4} names a hybrid
schedule with coarse bounds, not a row-only bound ablation.

\subsection{Complete main-evaluation results}

Table~\ref{tab:main-task-times} retains all 12 selected tasks. C and S denote CodeGen and StarCoder. Query and execution counts agree across repetitions; wall time does not. Two repetitions summarize the recorded observations but do not establish latency variability. Both original timings and all per-task counts are retained in the experimental records. The unit of generalization is the original task, not a repetition, generator, or candidate--test pair.

\begin{table*}[t]
  \centering
  \footnotesize
  \setlength{\tabcolsep}{4pt}
  \caption{All main-evaluation tasks: arithmetic mean verification wall time in seconds over two repetitions. Shape is distinct candidates $\times$ distinct generated tests. The zero-test task is retained.}
  \label{tab:main-task-times}
  \begin{tabular}{llrrrrr}
    \toprule
    Task & Model & Shape & Full (s) & Rows (s) & Hybrid-C (s) & CPE (s) \\
    \midrule
    HE/4 & C & $32\times23$ & 3.258 & 3.254 & 3.200 & 3.105 \\
    HE/5 & C & $32\times48$ & 7.930 & 7.659 & 7.843 & 7.262 \\
    HE/22 & S & $32\times48$ & 8.523 & 7.778 & 7.234 & 7.390 \\
    HE/60 & C & $32\times15$ & 1.604 & 1.079 & 0.899 & 1.061 \\
    HE/157 & S & $32\times48$ & 8.749 & 7.453 & 8.054 & 6.089 \\
    HE/163 & S & $32\times48$ & 9.554 & 11.250 & 9.115 & 6.908 \\
    MBPP/12 & C & $32\times0$ & 0.119 & 0.129 & 0.124 & 0.124 \\
    MBPP/70 & S & $32\times48$ & 9.031 & 8.618 & 8.722 & 6.483 \\
    MBPP/138 & S & $32\times48$ & 8.641 & 8.662 & 8.695 & 6.455 \\
    MBPP/478 & S & $32\times48$ & 10.132 & 10.233 & 9.392 & 8.580 \\
    MBPP/748 & C & $32\times48$ & 9.116 & 8.497 & 6.775 & 5.898 \\
    MBPP/766 & C & $32\times34$ & 5.740 & 4.309 & 3.595 & 3.603 \\
    \bottomrule
  \end{tabular}

\end{table*}

\subsection{Complete development results}

\paragraph{Matched-worker development runs.}
Table~\ref{tab:development-live-wall} includes all six instances chosen by a fixed identity-hash rule for the four-worker development run, including its two freshly generated Qwen instances. Each method has three repetitions. \textsc{Hybrid-S} uses the hybrid schedule with the tighter bounds, whereas \textsc{Hybrid-C} uses the coarser bounds. For consistency with the main presentation, the table reports arithmetic means of all three repetitions, even though the original development manifests also record medians. The original values and individual timings are retained in the underlying experimental records.

Scheduling effects vary across these development inputs: both Qwen instances have lower mean wall time with \textsc{Rows} than with \textsc{CPE}. Summed task-mean times are 25.259 seconds for \textsc{Hybrid-C} and 25.313 seconds for \textsc{CPE}. Table~\ref{tab:development-live-wall} retains every instance, complementing the aggregate advantage measured on the separate 12-task evaluation.

\begin{table*}[t]
  \centering
  \footnotesize
  \setlength{\tabcolsep}{4pt}
  \caption{All matched-worker development instances: arithmetic mean verification wall time (seconds) over three repetitions. Q denotes Qwen2.5-Coder-3B-Instruct; C and S denote CodeGen and StarCoder.}
  \label{tab:development-live-wall}
  \begin{tabular}{lllrrrrr}
    \toprule
    Task & Model & Shape & Full (s) & Rows (s) & Hybrid-S (s) & Hybrid-C (s) & CPE (s) \\
    \midrule
    MBPP/433 & S & $32\times48$ & 9.430 & 8.245 & 5.259 & 5.182 & 4.956 \\
    MBPP/301 & Q & $12\times24$ & 1.646 & 1.329 & 1.325 & 1.486 & 1.569 \\
    HE/35 & Q & $12\times22$ & 1.300 & 0.942 & 0.704 & 0.719 & 1.071 \\
    HE/77 & C & $32\times27$ & 4.591 & 4.215 & 3.351 & 3.292 & 3.486 \\
    HE/44 & S & $32\times48$ & 9.302 & 9.490 & 8.592 & 8.346 & 8.438 \\
    MBPP/760 & C & $32\times48$ & 8.112 & 7.567 & 6.241 & 6.233 & 5.793 \\
    \bottomrule
  \end{tabular}

\end{table*}

\paragraph{Saved-matrix replay.}
Table~\ref{tab:replay-summary} summarizes stored query counts at the original seed 0. The historical development split has 40 task identities and two generators per task, giving 80 instances. Three have no generated tests, and the replay covers the remaining 77 complete matrices, including four all-zero matrices. The Qwen analysis covers all 24 generated matrices. Every exact strategy preserves the selected index and full signature on these stored matrices. The historical and Qwen inputs cover 63 distinct source-task identities; task--model matrices are not independent task replicates. All per-instance counts, including the no-test records, are retained in the experimental records.

\textsc{CPE} uses 73,536 of 93,392 logical pairs on the historical matrices and 4,671 of 6,482 on Qwen, reductions of 21.26\% and 27.94\%. These aggregate query counts are not measured adaptive wall times. The original replay cost proxies omit adaptive execution and batching effects, so we do not report them as speedups. Query savings are also absent on some inputs: Qwen HumanEval/133 and MBPP/164 require the full matrix, as do seven complete historical instances.

The headers Rows-C and Rows-S denote \textsc{Rows} with coarse and tighter bounds; Hybrid-C and Hybrid-S denote \textsc{Hybrid-C} and \textsc{Hybrid-S}; CPE denotes the default partition algorithm with tighter bounds. The replay artifacts retain the corresponding keys \texttt{rows\_coarse}, \texttt{rows\_sharp}, \texttt{hybrid\_coarse}, \texttt{hybrid\_sharp}, and \texttt{partition\_sharp}.

\begin{table*}[t]
  \centering
  \footnotesize
  \setlength{\tabcolsep}{4pt}
  \caption{Saved-matrix replay aggregates at seed 0 under the square-root consensus score. Full gives all logical pairs; the partial-evaluation columns give queried pairs. All configurations have zero index and full-signature mismatches. These are query counts, not runtime speedups.}
  \label{tab:replay-summary}
  \begin{tabular}{lrrrrrrr}
    \toprule
    Source & Matrices & Full & Rows-C & Rows-S & Hybrid-C & Hybrid-S & CPE \\
    \midrule
    Historical & 77 & 93392 & 90773 & 90749 & 77952 & 77915 & 73536 \\
    Qwen & 24 & 6482 & 5415 & 5410 & 4563 & 4597 & 4671 \\
    \bottomrule
  \end{tabular}

\end{table*}

\subsection{Code, data, and evidence interpretation}

The code and data underlying this study are being organized separately
for a planned later release. They are not included in this submission.
The retained materials comprise the frozen selector and executor, fixed
main-evaluation inputs, original run records and manifests, and an offline
audit entry point. The full upstream generation archive remains available
from the B4 data DOI cited above.

The retained experimental records contain the complete main and development tables, individual main and matched-worker development repetitions, source-file SHA256 values, frozen input and implementation identities, and the distinction between logical and physical execution counts. Figure-generation scripts are also retained for the planned separate release. We verified that the sealed prediction archives match their recorded hashes and that the measured selector and executor sources match the frozen copies. The original comparison protocol is preserved alongside its results.

This evidence establishes the observed savings under the recorded execution contract. It does not establish optimal scheduling, general performance on repository-scale code agents, semantic correctness of generated programs, or a model-generation cost reduction. The remaining deployment question is whether the advantage persists on broader workloads and comparably strong execution engines while preserving the same observable selection contract.
}

\section{Limitations and Discussion}
\label{sec:discussion}

\paragraph{What reference preservation provides.}
CPE separates execution efficiency from the choice of selection rule. For a fixed candidate pool, fixed tests, and fixed pass/fail outcomes under the chosen execution contract, an implementation that returns the same candidate inherits that reference decision's success or failure on any subsequent ground-truth evaluation. This guarantee concerns agreement with the reference; it does not improve the semantic correctness of the selected code or validate generated tests. The stopping analysis supports the monotone signature-group scores defined in Section~\ref{sec:cpe-contract}, while the wall-time study uses the CodeT-score instantiation. The additional replay covers three other monotone scores. Objectives that depend on more than passes and group size require separate analysis.

\paragraph{Where savings arise.}
\textsc{CPE} can save work when a few tests divide unfinished candidates into blocks whose possible signature groups can no longer beat the current leader under the score and index tie rule. Savings can be small when many candidates remain compatible, ties require additional identity checks, or the decisive signatures emerge only after many tests. CPE may resolve the entire matrix. Certificate maintenance and small batches can then make partial execution slower. The observed wall-time gain is consequently a workload property, supported by the measured comparisons rather than by a universal speedup theorem.

\paragraph{Execution semantics and backend strength.}
The theory treats each code--test outcome as fixed. Fresh child processes, fixed seeds, and explicit timeout and exception handling reduce sources of instability in our measurements, but arbitrary programs may still depend on external state or execution timing. A different backend must preserve the same outcome contract before its costs can be compared as an equivalent implementation. Our common four-worker backend controls resources and isolation across methods; it is not evidence that exhaustive execution has been optimized over every possible batching, snapshotting, or process-reuse design.

\paragraph{Scope of the empirical evidence.}
The main comparison contains 12 source tasks, two timing repeats per method, and archived CodeGen/StarCoder candidate pools. Its focus on the partition algorithm is descriptive, as specified in the evaluation design. The broader development data include newly generated Qwen2.5-Coder samples, but they do not constitute a new confirmation after selecting that policy. Larger pools, longer tests, current coding-agent workloads, and other hardware configurations may change both the fraction of avoidable executions and scheduling costs. We report verification-component time and do not infer the same reduction in generation time, GPU work, or end-to-end application latency. A prospective evaluation of the fixed \textsc{CPE} policy on new tasks and a strong production-oriented backend would test those extensions.

\section{Conclusion}
\label{sec:conclusion}
Certified Partial Execution (CPE) determines a specified program-selection output from partial execution results. It maintains score bounds over revealed signatures and unfinished candidate blocks, with explicit treatment of numerical scores and candidate-index ties. Its stopping guarantee covers the monotone signature-group scores defined in this paper. On 77 historical matrices, the same partition evaluator preserves each of four scoring rules while reducing aggregate queries by 21.79--34.25\%. On the measured square-root-score workloads, \textsc{CPE} preserves the reference output while reducing physical executions by 26.0\% and aggregate verification wall time by 23.6\%. The accompanying task-level and development analyses identify how signature structure and scheduling determine those savings. CPE provides a concrete way to reduce the cost of acquiring evidence for an already specified program-selection decision.

\section*{Use of generative AI}
Generative AI tools assisted with method development, implementation, experimental scripting and analysis, manuscript preparation, and internal reviews. The author takes responsibility for the content, results, references, and conclusions.

\FloatBarrier
\bibliographystyle{abbrvnat}
\bibliography{references}
\clearpage
\appendix
\CPEAppendixProofs
\section{Additional Experimental Details}
\label{app:experiment-details}

\subsection{Program-selection comparison protocol}
\label{app:selection}

The comparisons in Tables~\ref{tab:selection}--\ref{tab:generality} concern the execution needed to recover a fixed selector's output. They use the same ordered candidates and supplied tests and measure logical queries on saved outcomes. Program correctness depends on the chosen selector and tests; preserving its output inherits that result.

\paragraph{Shared interface and budget controls.}
A query reveals one pass/fail bit. Every policy returns the entire chosen record, so the test-subsampling control freezes its selection and pays for all remaining tests of the selected candidate. On each matrix with $m$ tests, the 80\% control samples the nearest integer to $0.8m$ without replacement, rounding half up with a minimum of one. It uses a common shuffled order for all candidates. Completion adds 615 queries to 74,022 initial queries across the 77 historical matrices. The candidate-prefix control rounds the same way and uses all tests. Query counts have no assumed conversion to elapsed time.

\paragraph{Stopping on confidence.}
Our binary adaptation of Adaptive-Consistency~\citep{aggarwal2023ac} uses the original ordered candidate pool. For each test let $a$ and $b$ be its observed pass and fail counts. With a uniform beta prior, the probability assigned to the current majority being more likely is $I_{1/2}(1+\min(a,b),1+\max(a,b))$, where $I$ is the regularized incomplete beta function. Tied counts give one half. The first row prefix with geometric mean strictly above the threshold triggers selection, with the full matrix as fallback. We verified these probabilities independently using binomial sums. The original method varies the generation budget and compares outputs on up to ten tests; our adaptation observes binary outcomes on all supplied tests in a fixed pool. The reported .995 threshold was selected after inspecting the total query counts of six explored thresholds, as the closest total to CPE. This is a descriptive comparison at similar aggregate query cost, without matching each task's budget or measuring AC wall time.

\paragraph{Supported scorers.}
We use the B4 repository's ranking components for the square-root score, MaxPass, and binary MBR-Exec~\citep{b4repo2024}. All-zero rows are retained and ties select the earliest candidate. Binary MBR-Exec groups identical pass/fail rows: two failures do not reveal whether the underlying program outputs agree~\citep{shi2022mbr}. With $p$ passes and $c$ identical rows, the three additional CPE-compatible scores are $p$, $c$, and $pc$. The product follows the hard formulation in Menet et al.~\citep{menet2026testing}, distinct from the released square-root rule. All four rules use the same partition schedule and certificate, with each compared against its own exhaustive output. Posterior, soft-agreement, and test-reweighting scores generally require information beyond $p$ and $c$ and need bounds appropriate to their objectives.

\paragraph{A score-specific exact control.}
MaxPass row pruning processes candidates in order. A later row cannot beat the incumbent once its passes plus the number of unqueried tests are at most the incumbent's pass count. Completing every new incumbent guarantees the selected record. Our local failure-first variant prioritizes tests failed by the incumbent, breaking remaining ties by a shuffled order. Across the same 77 matrices it uses 65,214 queries on average (30.17\% saved), compared with 71,881.6 (23.03\%) for generic CPE under MaxPass; both preserve its exhaustive output. This shortcut exploits a bound on each program's own pass count. It cannot be applied directly to a consensus score that also rewards group support, because a losing program can still support a winning group. CPE's cross-score guarantee does not imply that its schedule is query-optimal for every supported rule.

\paragraph{Reproduction.}
The retained experimental records include the observation interface, scorer mappings, per-seed predictions, query counts, independent checks, and original exploratory records. Tables~\ref{tab:selection}--\ref{tab:generality} present the fixed-selector comparisons relevant to this paper's execution claim; these records also retain the exploratory configurations. These are comparisons of selection and evidence acquisition on fixed inputs, not reproductions of complete code-generation pipelines.

\subsection{Internal execution configurations}
\label{app:configuration-controls}

CPE uses the partition schedule and the sharper unrevealed-signature bound. The row-completion variant (\textsc{Rows}) uses the same bounds but completes the earliest candidate in each selected block. This comparison changes only the acquisition schedule. The hybrid/coarse variant (\textsc{Hybrid-C}) interleaves row and block actions and uses the coarse bound, so it changes both schedule and bound tightness. The development-only \textsc{Hybrid-S} keeps the hybrid schedule and uses the sharper bound. Appendix~\ref{app:cpe-policies} specifies the actions and fixed parameters.

Table~\ref{tab:configuration-controls} retains all four arms of the original 12-task study. Their 96 runs include 24 Full runs, 24 CPE runs, and 48 runs of the two internal variants. Every one of the 72 partial-evaluation runs matches its checked reference candidate and complete signature. CPE's aggregate verification time is 20.23\% lower than the row-completion variant's, with 21.03\% fewer physical executions. It is faster than Rows on all 12 tasks and than Hybrid-C on nine; this does not establish an optimal schedule. Hybrid-C was the original primary arm and did not establish superiority over all prelisted controls. The decision to foreground the partition algorithm is the descriptive interpretation stated in Section~\ref{sec:experiments}.

\begin{table*}[t]
\centering
\small
\setlength{\tabcolsep}{5pt}
\caption{\textbf{Internal execution configurations under the same score.} The full original four-arm comparison on 12 tasks. Wall time sums per-task means over two repetitions; counts agree across repeats. All partial runs preserve the exhaustive candidate and complete record. Rows versus CPE isolates scheduling; Hybrid-C versus CPE changes scheduling and bound tightness together.}
\label{tab:configuration-controls}
\begin{tabular}{lllrrr}
\toprule
Configuration & Acquisition schedule & Unrevealed bound & Wall (s) & Queries & Executed \\
\midrule
Full & Exhaustive & --- & 82.396 & 14,592 & 13,979 \\
Rows & Row completion & Sharp & 78.921 & 13,685 & 13,102 \\
Hybrid-C & Row/block hybrid & Coarse & 73.649 & 12,363 & 11,790 \\
\textbf{CPE} & \textbf{Partition} & \textbf{Sharp} & \textbf{62.959} & \textbf{10,945} & \textbf{10,346} \\
\bottomrule
\end{tabular}
\end{table*}

\begin{figure*}[t]
\centering
\includegraphics[width=\textwidth]{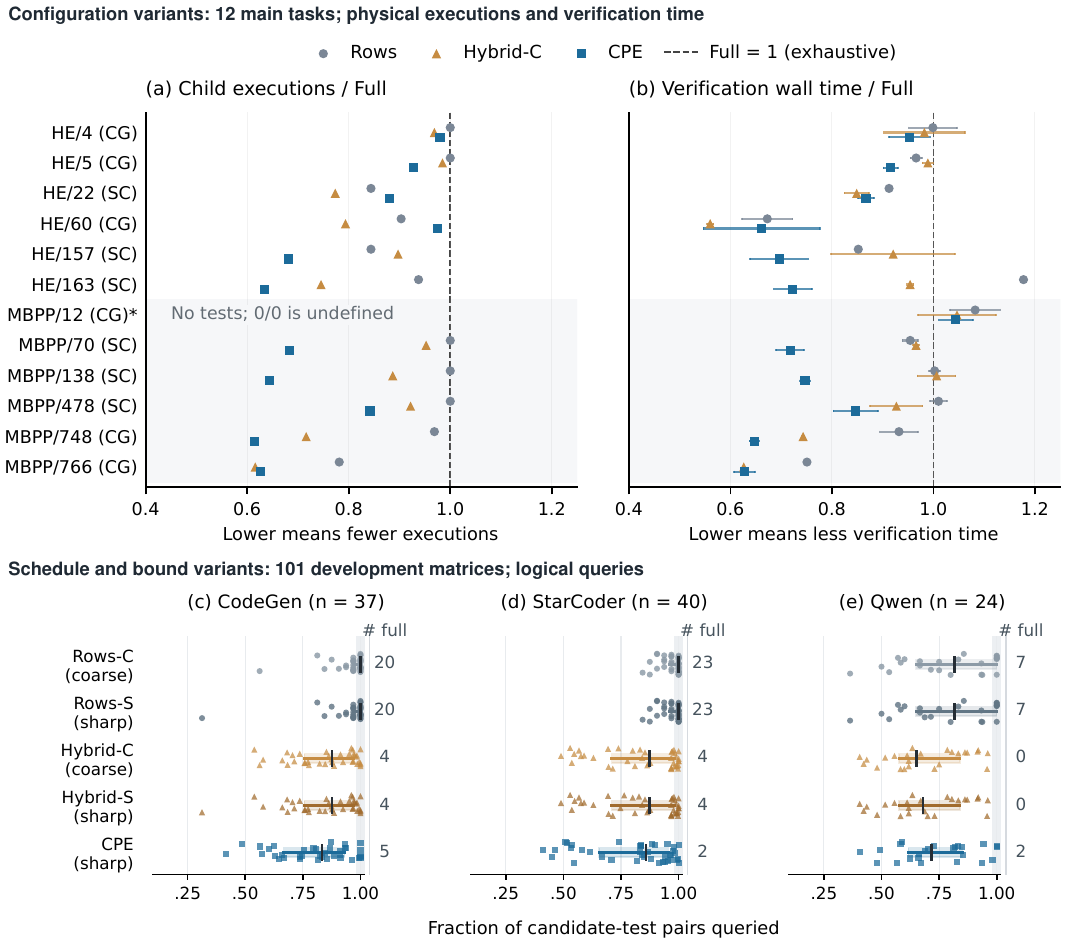}
\caption{\textbf{Controlled execution variants on all recorded workloads.}
All panels use the square-root consensus score with the recorded input weights.
(a--b) The 12 main tasks with each partial configuration divided by its paired Full result; thin timing lines span the two observations. (c--e) All 101 complete development matrices at seed 0. Rows-C and Rows-S are row-completion variants with coarse and sharper bounds; Hybrid-C and Hybrid-S are hybrid variants with coarse and sharper bounds; CPE is the default partition algorithm with sharper bounds. Points are query fractions, bars are interquartile ranges, ticks are medians, and counts identify full-matrix cases. These are local configurations of the common certificate. Task-level variation, including cases where an internal variant is faster or needs fewer queries, is retained.}
\label{fig:configuration-controls}
\end{figure*}

\subsection{Query-priority checks}
\label{sec:inherited-priorities}

The stopping certificate is independent of the query priority. We checked seven priorities within the same CPE partition engine on all 101 nonempty development matrices with seeds 0--4: fixed shuffled order, pure balanced splitting, total and additional failure coverage, adaptive random max--min Jaccard, cost-cognizant coverage, and the original CPE priority~\citep{nowak2011,rothermel2001,jiang2009,malishevsky2006}. All 3,535 policy--seed--matrix runs preserve the exhaustive candidate index and complete signature. Coverage and cost features use only already acquired observations. These local adaptations test the certificate under alternative acquisition choices; they are not independent reproductions of the cited testing systems. The original priority is not uniformly the most economical, and CPE makes no query-optimality claim.

The complete per-seed query results, adapters, frozen matrices, and recorded query orders are retained in the experimental records. The actual verification-time comparison remains Table~\ref{tab:main-results}.

\subsection{Effective partition priority}
\label{app:inherited-priorities}

The shared balanced-split expression~\eqref{eq:cpe-shared-column} in Section~\ref{app:cpe-policies} counts passing and failing completed candidates compatible with the unfinished block, and favors a larger minimum of those two counts~\citep{nowak2011}. Under the partition schedule, however, the only completed candidate that can remain compatible with an unfinished block is the initial candidate 0. A later row completion removes a singleton block, and a full-column completion removes a terminal child; their signatures cannot belong to any remaining block's disjoint domain. The earlier-member branch adds no exception: candidate 0 has no earlier index, and every other revealed signature has no compatible unfinished block. Thus the balanced-split score is always zero, and the pure balanced control makes the same query choices as fixed shuffled order for each seed.

The default CPE priority also contains a failure-count preference. In a block compatible with candidate 0, it prefers unqueried tests that candidate 0 failed and breaks remaining ties by the seeded order; in other blocks it uses the seeded order alone. The equality between pure balanced splitting and fixed order follows from this state structure, not from a second independent empirical gain. Hybrid schedules can expose additional compatible completed signatures, so this degeneracy need not hold for them. The archived seed-0 traces of the original priority match the preexisting recorded hashes on all 101 matrices.

\subsection{Boolean execution contract}
\label{app:execution-contract}

For the archived workloads, candidate source is the public task prompt
concatenated with the selected completion. Each test must parse as a single
Python \texttt{assert} containing a direct call to the task's entry-point
name. Both candidate and test must pass the fixed abstract syntax tree (AST)
checks and compile successfully. These checks restrict imports to an explicit module list,
reject designated dynamic-execution and I/O names, private attributes,
and bare or \texttt{BaseException} handlers. The executor source records their complete implementation,
including the exact lists.

Each admitted cell starts in a fresh child with a new execution namespace.
The compiled candidate is executed first, followed by the compiled assertion
in that same namespace, so candidate initialization is repeated for every
test. The worker parent only compiles and dispatches; it never executes
generated code. The supplied \texttt{print} builtin is a no-op, module
access uses the frozen wrappers, the hash seed is 0, and Python's random
generator is reset to seed 0 before each cell. These transformations apply
to both exhaustive and partial evaluation and jointly define the reference
execution contract.

An alarm limits candidate-plus-test execution to 0.25 seconds. The parent
has a separate 1.0-second child-response watchdog. The inherited resource
settings include a 768~MiB address-space limit, 32 file descriptors, no
core files or output-file growth, and the recorded CPU limits. Table~
\ref{tab:execution-contract} gives the outcome mapping. A pool or IPC
protocol error invalidates a run rather than silently becoming a valid
matrix entry. All reported main runs completed without such an error.
The proof is conditional on fixed outcomes under this contract;
queried-cell agreement with fresh full executions is its empirical check.
Cell durations normally measure the timed execution segment;
preflight rejections have duration zero. Synthetic crash/watchdog records
use the entire child-lifecycle wall duration. Durations may overlap across workers.

\begin{table*}[t]
\centering
\small
\caption{The common pass/fail rules and physical-execution accounting.
A logical query can be resolved without a child when preflight rejects its
candidate or test. Pool-worker startup is timed but is not a cell execution.}
\label{tab:execution-contract}
\begin{tabularx}{\textwidth}{Xcc}
\toprule
Observed outcome & Matrix entry & Counts a child execution? \\
\midrule
Candidate and assertion both finish normally & 1 & Yes \\
AST rejection or candidate/test compilation failure & 0 & No \\
Assertion failure or another execution exception & 0 & Yes \\
Cell alarm, child crash without a reply, or child-response watchdog & 0 & Yes \\
Pool or IPC protocol error & Run error & Not a valid result \\
\bottomrule
\end{tabularx}
\end{table*}

\subsection{Input provenance and reproducibility}

\paragraph{Historical archive.}
The historical inputs are drawn from the B4 authors' public replication data, DOI \nolinkurl{10.5281/zenodo.13737381}~\citep{b4data2024}. The record specifies CC-BY-4.0. Our copy of \texttt{data.zip} has 419,346,893 bytes and matches the published MD5 checksum \nolinkurl{f37aa511ab005c70d98883fb25c0fcfe}. The repository snapshot used in this study is commit \nolinkurl{ae5f83e42c817a42b6819fd154e20ba8dc8e6a71}. The archive's four relevant configurations are CodeGen and StarCoder on HumanEval and sanitized MBPP. B4 identifies these generators as the 16B Python monolingual CodeGen and original StarCoder~\citep{b4_2024}. Their file names record temperature 0.8, top-$p$ 0.95, 100 samples, and a \texttt{max300} generation setting. Our experiment does not regenerate these samples, and the historical model-weight revision is not recorded in our inputs.

The artifact name \texttt{b4\_float} identifies the floating-point CodeT-score expression in the historical reference implementation. The timing study uses this score with unit weights for distinct candidates and tests and a deterministic first-index tie rule. The B4 replication archive supplies the original generated candidates and tests~\citep{b4_2024,b4data2024}.

\paragraph{Main task selection.}
The archive provides 164 eligible HumanEval and 427 eligible sanitized-MBPP identities common to both archived generators. A task-identity hash split first reserved development and evaluation queues. The main evaluation takes the first six remaining identities per benchmark after excluding all development identities, alternating generators by rank. Selection is independent of execution outcomes. Content hashes cap candidates at 32 and tests at 48; the retained items are ordered by their first source occurrence. No selected task is replaced after execution. The fixed run plan allows no retries, uses a 900-second work budget with 15 seconds reserved for finalization, and has a 1,200-second outer timeout. Every main-evaluation run completed within that run.

The CPU image is Debian slim with Python~3.12 and NumPy~1.26.4; the recorded runtime is Python~3.12.16 on Linux with gVisor. Modal is requested to allocate four CPUs and 8~GiB RAM. A physical CPU model is not recorded, so we make no claim about a particular processor. The revealed signatures and query transcripts are checked against fresh exhaustive executions, including across repetitions, rather than against an old development matrix with a potentially different execution contract.

\paragraph{Fresh Qwen development inputs.}
The development generator is \texttt{Qwen/Qwen2.5-Coder-3B-Instruct}, model commit \nolinkurl{488639f1ff808d1d3d0ba301aef8c11461451ec5}. We sample 12 HumanEval and 12 original-MBPP tasks by identity hash. The original MBPP source is \texttt{mbpp.jsonl}, restricted to IDs 11--510; it is a different source version from the historical sanitized-MBPP inputs. We do not combine the two sources to make a generator-quality comparison.

Generation uses one NVIDIA H100 80GB HBM3, bfloat16 weights, scaled dot-product attention, PyTorch~2.5.1 with CUDA~12.4, and Transformers~4.46.3. For each task we sample 16 code completions of at most 384 new tokens, and four test completions of at most 256 new tokens, at temperature 0.9 and top-$p$ 0.95. The four test prompts request ordinary examples, boundary examples, duplicate-containing examples where applicable, and independently constructed simple examples; each requests eight assertions. Seeds are derived deterministically from the task hash. Syntactic and interface checks, AST deduplication, and a cap of 24 distinct assertions produce 6--16 distinct candidates and 5--24 distinct tests per task. Multiplicities of the retained candidates and tests are used as weights for these Qwen experiments.

For MBPP, the native entry-point name is identified from public test-call syntax, and the function header is extracted from the canonical AST with its body replaced by \texttt{pass}. Neither a canonical implementation body nor an official assertion is supplied to the generator or selector. The historical main-evaluation preparation decodes only task identifiers, public prompts, and entry-point metadata; its evaluation-only companion is not used by the selector.

The 24-task generation run records 213.061 seconds in generation calls and 37.531 seconds for model loading. Its original matrix-collection executor used one process per candidate row. These numbers are provenance, not a measured end-to-end speedup for the later four-worker partial executor. That later executor uses a fresh fork per cell; some previously saved matrices differ under the changed execution semantics. We therefore validate every later partial run against a fresh full reference under the same later semantics and do not use old-matrix agreement as its correctness criterion.

\paragraph{Mapping archived identifiers to the current presentation.}
The frozen run records retain their original bytes and internal arm identifiers. The default CPE algorithm was called CPE-Partition in earlier presentations. The identifiers map
\texttt{full4} to \textsc{Full}, \texttt{rows4} to \textsc{Rows},
\texttt{coarse4} to \textsc{Hybrid-C}, and \texttt{partition4} to
\textsc{CPE}. The development-only \texttt{hybrid4} arm is
\textsc{Hybrid-S}. In particular, \texttt{coarse4} names a hybrid
schedule with coarse bounds, not a row-only bound ablation.

\subsection{Complete main-evaluation results}

Table~\ref{tab:main-task-times} retains all 12 selected tasks. C and S denote CodeGen and StarCoder. Query and execution counts agree across repetitions; wall time does not. Two repetitions summarize the recorded observations but do not establish latency variability. Both original timings and all per-task counts are retained in the experimental records. The unit of generalization is the original task, not a repetition, generator, or candidate--test pair.

\begin{table*}[t]
  \centering
  \footnotesize
  \setlength{\tabcolsep}{4pt}
  \caption{All main-evaluation tasks: arithmetic mean verification wall time in seconds over two repetitions. Shape is distinct candidates $\times$ distinct generated tests. The zero-test task is retained.}
  \label{tab:main-task-times}
  \begin{tabular}{llrrrrr}
    \toprule
    Task & Model & Shape & Full (s) & Rows (s) & Hybrid-C (s) & CPE (s) \\
    \midrule
    HE/4 & C & $32\times23$ & 3.258 & 3.254 & 3.200 & 3.105 \\
    HE/5 & C & $32\times48$ & 7.930 & 7.659 & 7.843 & 7.262 \\
    HE/22 & S & $32\times48$ & 8.523 & 7.778 & 7.234 & 7.390 \\
    HE/60 & C & $32\times15$ & 1.604 & 1.079 & 0.899 & 1.061 \\
    HE/157 & S & $32\times48$ & 8.749 & 7.453 & 8.054 & 6.089 \\
    HE/163 & S & $32\times48$ & 9.554 & 11.250 & 9.115 & 6.908 \\
    MBPP/12 & C & $32\times0$ & 0.119 & 0.129 & 0.124 & 0.124 \\
    MBPP/70 & S & $32\times48$ & 9.031 & 8.618 & 8.722 & 6.483 \\
    MBPP/138 & S & $32\times48$ & 8.641 & 8.662 & 8.695 & 6.455 \\
    MBPP/478 & S & $32\times48$ & 10.132 & 10.233 & 9.392 & 8.580 \\
    MBPP/748 & C & $32\times48$ & 9.116 & 8.497 & 6.775 & 5.898 \\
    MBPP/766 & C & $32\times34$ & 5.740 & 4.309 & 3.595 & 3.603 \\
    \bottomrule
  \end{tabular}

\end{table*}

\subsection{Complete development results}

\paragraph{Matched-worker development runs.}
Table~\ref{tab:development-live-wall} includes all six instances chosen by a fixed identity-hash rule for the four-worker development run, including its two freshly generated Qwen instances. Each method has three repetitions. \textsc{Hybrid-S} uses the hybrid schedule with the tighter bounds, whereas \textsc{Hybrid-C} uses the coarser bounds. For consistency with the main presentation, the table reports arithmetic means of all three repetitions, even though the original development manifests also record medians. The original values and individual timings are retained in the underlying experimental records.

Scheduling effects vary across these development inputs: both Qwen instances have lower mean wall time with \textsc{Rows} than with \textsc{CPE}. Summed task-mean times are 25.259 seconds for \textsc{Hybrid-C} and 25.313 seconds for \textsc{CPE}. Table~\ref{tab:development-live-wall} retains every instance, complementing the aggregate advantage measured on the separate 12-task evaluation.

\begin{table*}[t]
  \centering
  \footnotesize
  \setlength{\tabcolsep}{4pt}
  \caption{All matched-worker development instances: arithmetic mean verification wall time (seconds) over three repetitions. Q denotes Qwen2.5-Coder-3B-Instruct; C and S denote CodeGen and StarCoder.}
  \label{tab:development-live-wall}
  \begin{tabular}{lllrrrrr}
    \toprule
    Task & Model & Shape & Full (s) & Rows (s) & Hybrid-S (s) & Hybrid-C (s) & CPE (s) \\
    \midrule
    MBPP/433 & S & $32\times48$ & 9.430 & 8.245 & 5.259 & 5.182 & 4.956 \\
    MBPP/301 & Q & $12\times24$ & 1.646 & 1.329 & 1.325 & 1.486 & 1.569 \\
    HE/35 & Q & $12\times22$ & 1.300 & 0.942 & 0.704 & 0.719 & 1.071 \\
    HE/77 & C & $32\times27$ & 4.591 & 4.215 & 3.351 & 3.292 & 3.486 \\
    HE/44 & S & $32\times48$ & 9.302 & 9.490 & 8.592 & 8.346 & 8.438 \\
    MBPP/760 & C & $32\times48$ & 8.112 & 7.567 & 6.241 & 6.233 & 5.793 \\
    \bottomrule
  \end{tabular}

\end{table*}

\paragraph{Saved-matrix replay.}
Table~\ref{tab:replay-summary} summarizes stored query counts at the original seed 0. The historical development split has 40 task identities and two generators per task, giving 80 instances. Three have no generated tests, and the replay covers the remaining 77 complete matrices, including four all-zero matrices. The Qwen analysis covers all 24 generated matrices. Every exact strategy preserves the selected index and full signature on these stored matrices. The historical and Qwen inputs cover 63 distinct source-task identities; task--model matrices are not independent task replicates. All per-instance counts, including the no-test records, are retained in the experimental records.

\textsc{CPE} uses 73,536 of 93,392 logical pairs on the historical matrices and 4,671 of 6,482 on Qwen, reductions of 21.26\% and 27.94\%. These aggregate query counts are not measured adaptive wall times. The original replay cost proxies omit adaptive execution and batching effects, so we do not report them as speedups. Query savings are also absent on some inputs: Qwen HumanEval/133 and MBPP/164 require the full matrix, as do seven complete historical instances.

The headers Rows-C and Rows-S denote \textsc{Rows} with coarse and tighter bounds; Hybrid-C and Hybrid-S denote \textsc{Hybrid-C} and \textsc{Hybrid-S}; CPE denotes the default partition algorithm with tighter bounds. The replay artifacts retain the corresponding keys \texttt{rows\_coarse}, \texttt{rows\_sharp}, \texttt{hybrid\_coarse}, \texttt{hybrid\_sharp}, and \texttt{partition\_sharp}.

\begin{table*}[t]
  \centering
  \footnotesize
  \setlength{\tabcolsep}{4pt}
  \caption{Saved-matrix replay aggregates at seed 0 under the square-root consensus score. Full gives all logical pairs; the partial-evaluation columns give queried pairs. All configurations have zero index and full-signature mismatches. These are query counts, not runtime speedups.}
  \label{tab:replay-summary}
  \begin{tabular}{lrrrrrrr}
    \toprule
    Source & Matrices & Full & Rows-C & Rows-S & Hybrid-C & Hybrid-S & CPE \\
    \midrule
    Historical & 77 & 93392 & 90773 & 90749 & 77952 & 77915 & 73536 \\
    Qwen & 24 & 6482 & 5415 & 5410 & 4563 & 4597 & 4671 \\
    \bottomrule
  \end{tabular}

\end{table*}

\subsection{Code, data, and evidence interpretation}

The code and data underlying this study are being organized separately
for a planned later release. They are not included in this submission.
The retained materials comprise the frozen selector and executor, fixed
main-evaluation inputs, original run records and manifests, and an offline
audit entry point. The full upstream generation archive remains available
from the B4 data DOI cited above.

The retained experimental records contain the complete main and development tables, individual main and matched-worker development repetitions, source-file SHA256 values, frozen input and implementation identities, and the distinction between logical and physical execution counts. Figure-generation scripts are also retained for the planned separate release. We verified that the sealed prediction archives match their recorded hashes and that the measured selector and executor sources match the frozen copies. The original comparison protocol is preserved alongside its results.

This evidence establishes the observed savings under the recorded execution contract. It does not establish optimal scheduling, general performance on repository-scale code agents, semantic correctness of generated programs, or a model-generation cost reduction. The remaining deployment question is whether the advantage persists on broader workloads and comparably strong execution engines while preserving the same observable selection contract.

\end{document}